\documentclass[letterpaper]{article} 
\usepackage{aaai2027}  
\usepackage[hyphens]{url}  
\usepackage{graphicx} 
\usepackage{natbib}  
\usepackage{caption} 
\usepackage{algorithm}
\usepackage{algorithmic}

\usepackage{amsmath,amsfonts}
\usepackage{multirow}   
\usepackage{makecell}   

\nocopyright

\usepackage{newfloat}
\usepackage{listings}
\DeclareCaptionStyle{ruled}{labelfont=normalfont,labelsep=colon,strut=off} 
\floatstyle{ruled}
\newfloat{listing}{tb}{lst}{}
\floatname{listing}{Listing}

\usepackage{booktabs}

\title{Learning Spectrally Expressive Music Representations through \\ Frequency-Dependent and Structure-Preserving Spectrogram Modeling}
\author{
    Fei Shi, 
    Weiping Tu\corresponding, 
    Yuhong Yang, 
    Huiyu Zhang, 
    Yang Yang
}
\affiliations{
    National Engineering Research Center for Multimedia Software, School of Computer Science, Wuhan University, China \\ 

    seanfelix@whu.edu.cn, tuweiping@whu.edu.cn
}

\begin{document}

\maketitle

\begin{abstract}
Music representation learning is fundamental to both music compression and generation. However, existing neural representations often fail to adequately reflect the non-uniform distribution of musical information across frequency and to preserve fine-grained time–frequency structures, limiting spectral fidelity and the exploitation of spectral organization in generative modeling.
We propose a music representation learning framework that learns spectrally expressive music representations through frequency-dependent and structure-preserving spectrogram modeling.
Specifically, we introduce a subband representation backbone that allocates representation capacity according to the frequency-dependent characteristics of music.
To preserve spectral structures, we further develop aliasing-controlled and input-adaptive sampling mechanisms that mitigate distortion caused by conventional downsampling operations.
Building upon the learned tokens, we propose a generative modeling scheme structured around their intrinsic spectral dependencies.
These designs constitute MuseCodec for compression and MuseGen for generation.
Extensive experiments demonstrate state-of-the-art reconstruction quality, together with improved generation coherence and efficiency, highlighting the proposed framework as an effective foundation for high-fidelity music compression and generation.
\end{abstract}


\section{Introduction}

Music representation learning is a fundamental problem underlying both music compression and generation. 
Music commonly spans a broad frequency range, contains multiple simultaneous sources, and exhibits rich harmonic, transient, and other complex spectral structures whose information and perceptual importance vary substantially across frequency~\cite{amatriain2002spectral,fedorenko2012}.
An effective music representation should preserve these diverse musical characteristics while remaining sufficiently compact for compression and expressive for generative modeling.

\begin{figure}[t]
    \centering
    \includegraphics[width=1.0\columnwidth]{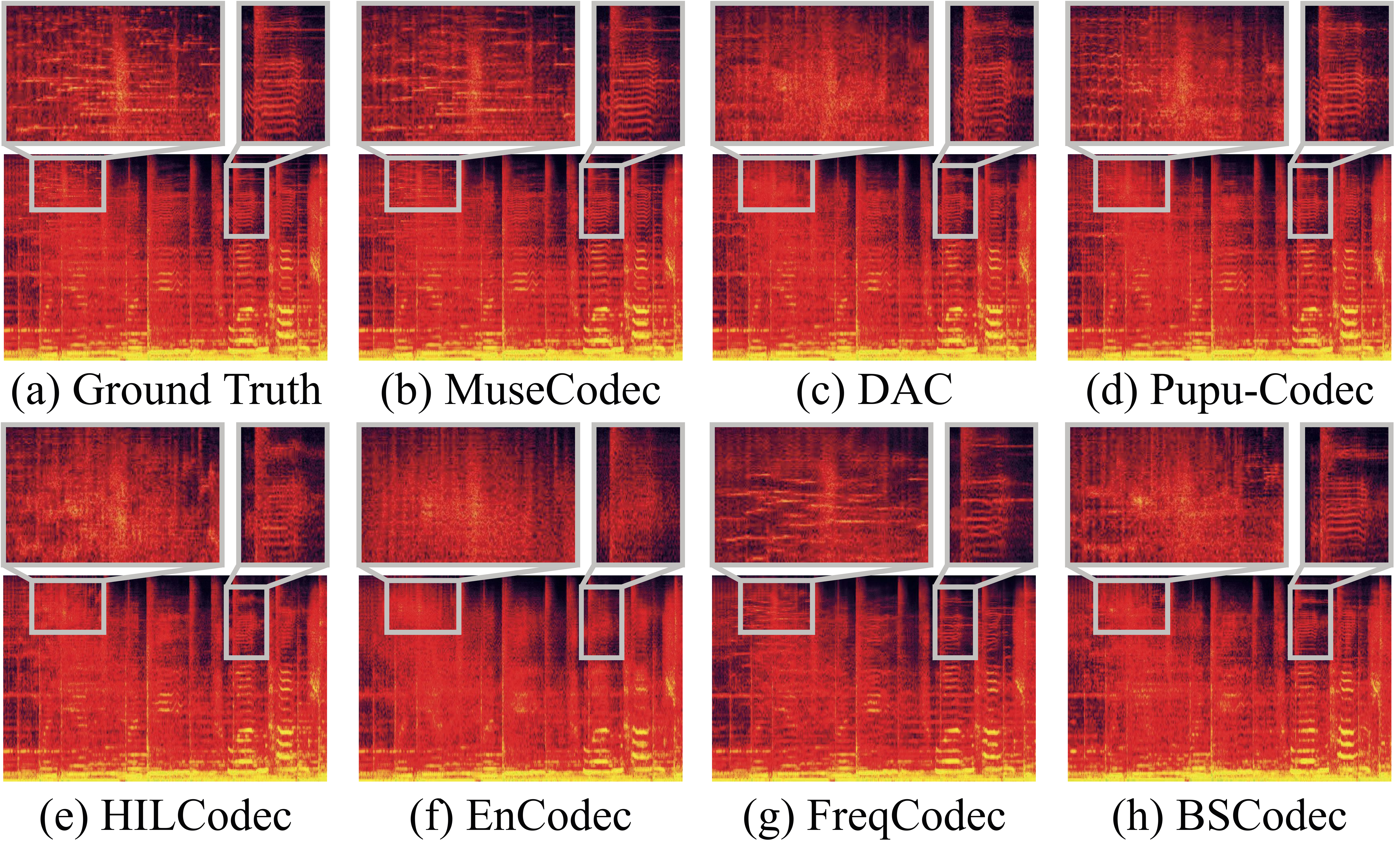}
    \caption{Spectrogram reconstruction comparison of the proposed method and compression baselines at around 16~kbps on a music sample with wind chimes and female vocals.
    }
    \label{fig:spectrorecon}
\end{figure}

Existing neural music representations broadly follow two directions.
Waveform-domain methods encode raw audio into temporally organized latent sequences through an encoder-quantizer-decoder architecture~\cite{soundstream2021}.
Spectral-domain methods instead operate on transformed features, such as Short-Time Fourier Transform (STFT) representations, allowing frequency-domain information to participate more directly in representation formation~\cite{funcodec2024}.
In both directions, quantized latents provide compact discrete representations for music compression and can further serve as token sequences for generative modeling~\cite{audiolm2023,musiclm2023}.

\begin{figure*}[t]
\centering
\includegraphics[width=1.0\textwidth]{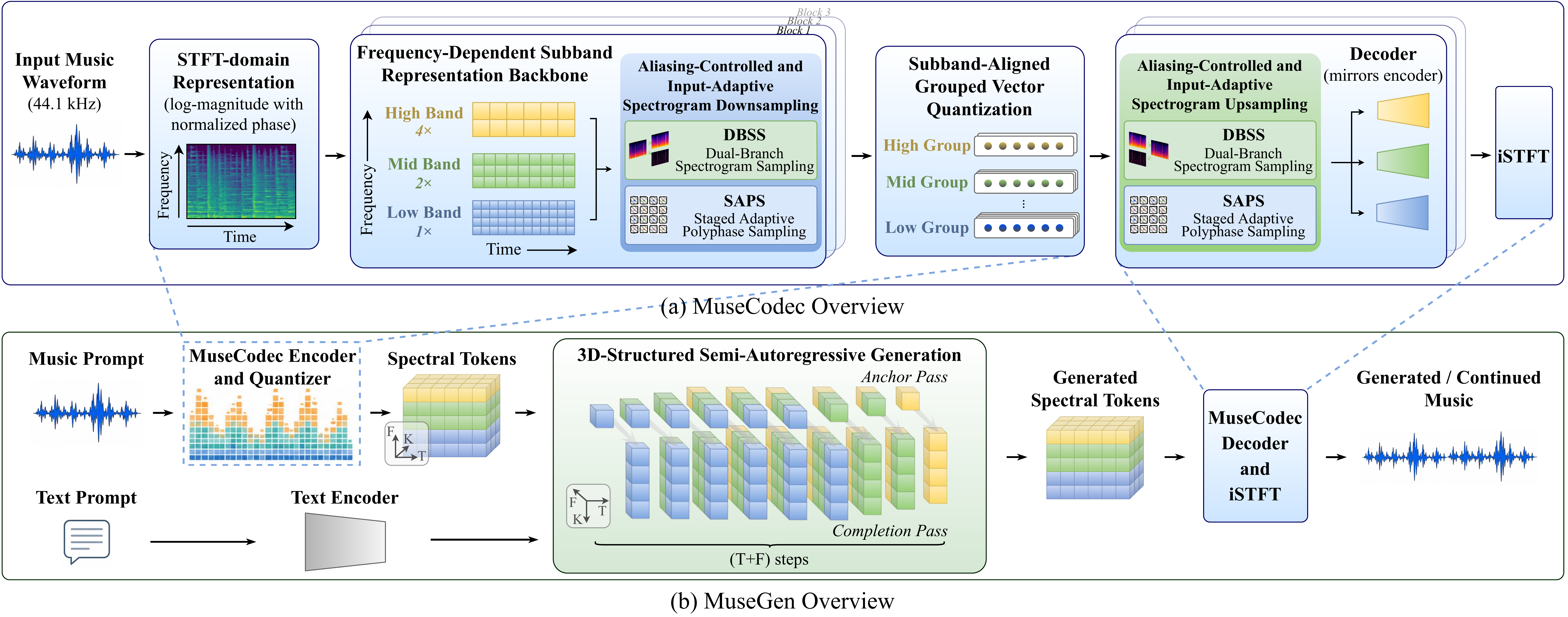}
\caption{Overview of the proposed framework. MuseCodec forms compact and high-fidelity spectral tokens through a frequency-dependent subband representation backbone, DBSS, SAPS, and subband-aligned quantization. MuseGen models the resulting spectral token space with 3D Structured Semi-Autoregressive Generation for conditional music generation. 
}
\label{fig:framework}
\end{figure*}

Substantial progress has been made in both waveform- and spectral-domain representation learning through improved quantization, decoding, semantic modeling, and adversarial training~\cite{encodec2022,dac2023,ai2024apcodec,hilcodec2024,mimi2024,wavtokenizer2025,pupucodec2025}.
In both domains, strided and transposed convolutional sampling operations are widely adopted to reduce representation resolution during encoding and restore it during reconstruction.
More specifically, recent multi-band methods introduce frequency-aware representation designs that better reflect the frequency-dependent structure of music.
MUFFIN reallocates quantization capacity across latent frequency~\cite{ng2025muffin}, BSCodec processes separated subbands with parallel pipelines~\cite{wang2026bscodec}, and TQCodec introduces band-dependent channel dimensions across selected subbands~\cite{he2026tqcodec}. 
Building upon these representations, modern music generation systems employ autoregressive, masked, or parallel strategies to improve the quality and efficiency of codec-token generation~\cite{musicgen2023,magnet2024,NEURIPS2023_054f771d}.

Nevertheless, existing representations still struggle to preserve time-frequency structures of music signals.
This limitation can be examined through spectrograms, which describe how signal content is distributed over time and frequency and make musical structures explicitly observable. 
As illustrated in Fig.\ref{fig:spectrorecon}, existing representations may blur spectral details, weaken high-frequency transients, and distort harmonic patterns.
These limitations arise from three aspects.
First, existing methods only partially consider the non-uniform distribution of musical information across frequency.
Second, commonly used downsampling operations, such as strided sampling, may introduce aliasing as the Nyquist limit decreases and remain sensitive to shifts of sparse local structures~\cite{chaman2021truly}.
Third, most generative models built upon waveform-domain tokens lack effective mechanisms for exploiting spectral structures, whose spectral dependencies increase modeling complexity.

Motivated by these observations, we seek to learn spectrally expressive music representations that preserve time-frequency structures under compact tokenization and expose their spectral organization for generative modeling.
We achieve this through a music representation learning framework with frequency-dependent and structure-preserving spectrogram modeling.
First, a subband representation backbone assigns different resolutions across spectral regions according to the frequency-dependent distribution of musical information.
Second, an aliasing-controlled and input-adaptive sampling pipeline combines Dual-Branch Spectrogram Sampling (DBSS), which preserves both spectral contours and fine-grained details through complementary low-pass and high-pass branches, with Staged Adaptive Polyphase Sampling (SAPS), which adapts the sampling process to preserve sparse spectral patterns. 
Third, a semi-autoregressive generation scheme addresses the complexity of modeling spectral tokens by structuring token prediction according to spectral dependencies, improving generation coherence and quality–complexity trade-offs.
The resulting framework comprises MuseCodec for representation learning and compression, and MuseGen for generation, as illustrated in Fig.\ref{fig:framework}. 
Our contributions are summarized as follows:
\begin{itemize}
\item We propose a frequency-dependent subband representation design that allocates representation capacity according to the distribution of musical information. 
\item We introduce aliasing-controlled and input-adaptive sampling mechanisms that preserve fine-grained time–frequency structures, mitigating spectral distortion caused by conventional downsampling operations.
\item We develop a semi-autoregressive generative modeling scheme structured around the intrinsic spectral dependencies of learned representations, preserving essential spectral structures while enabling parallelized modeling.
\item We integrate the proposed designs into MuseCodec for music compression and MuseGen for generation, with extensive experiments demonstrating state-of-the-art music reconstruction and strong generation performance.
\end{itemize}

\section{Related Works}

\subsection{Codec-Based Audio Representation Learning}

Neural audio codecs typically encode either raw waveforms or transformed features into latent representations, discretize them with vector quantization, and reconstruct audio using neural decoders~\cite{soundstream2021,encodec2022,ai2024apcodec,funcodec2024}.
Subsequent works improve quantization~\cite{hificodec2023,mimi2024,wavtokenizer2025}, reconstruction fidelity~\cite{dac2023,hilcodec2024,pupucodec2025,feng2025stftcodec}, and semantic usefulness~\cite{semanticodec2024}.
Recent methods further incorporate frequency awareness into representation learning. MUFFIN allocates quantization capacity across latent frequency, while retaining full-band temporal modeling~\cite{ng2025muffin}. BSCodec processes separated waveform bands with parallel pipelines, but applies identical modeling structures across bands~\cite{wang2026bscodec}. TQCodec varies channel capacity for selected subbands, while most subbands remain uniformly modeled~\cite{he2026tqcodec}. Their adaptivity to the frequency-dependent characteristics of music is still limited. 

\subsection{Aliasing-Aware and Input-Adaptive Sampling}

Convolutional downsampling and upsampling typically handle aliasing and sampling phase selection only implicitly. 
Although learned filters may reduce aliasing in practice, they must simultaneously preserve fine details for high-fidelity reconstruction.
Anti-aliased CNNs make aliasing control more explicit by applying low-pass filtering before downsampling~\cite{zhang2019making}, with later works introducing adaptive variants~\cite{ribeiro2021convolutionalaliasing,vasconcelos2021impactaliasing,zou2023delving}. These methods improve stability, but may remove useful high-frequency details.
Adaptive Polyphase Sampling selects sampling phases adaptively to feature-map energy~\cite{chaman2021truly}, with subsequent extensions to upsampling and trainable variants~\cite{chaman2021trulyup,rojas2022learnablelps}. 
However, these methods are primarily designed for generic visual features and fall short of jointly controlling aliasing and preserving fine-grained structures in music representation learning.

\subsection{Codec-Token-Based Music Generation}

Discrete audio tokens are widely used for generative modeling.
AudioLM and MusicLM demonstrate high-quality synthesis from codec tokens~\cite{audiolm2023,musiclm2023}. MusicGen simplifies music generation by training a single-stage transformer with efficient codebook interleaving~\cite{musicgen2023}. Other works explore parallel strategies~\cite{garcia2023vampnet,magnet2024}, and Multi-Band Diffusion introduces frequency-specific generation while retaining temporal tokens~\cite{NEURIPS2023_054f771d}. 
Most systems nevertheless model waveform-domain codec tokens, leaving intrinsic spectral structures of music only implicitly exploited, while generation with spectrally structured tokens requires modeling their multidimensional dependencies and is inherently complex and challenging.

\section{Proposed MuseCodec}

MuseCodec learns spectrally expressive music representations.
Given an input waveform, we compute complex STFT $Z \in \mathbb{C}^{F \times T}$, where $F$ and $T$ denote the frequency and time dimensions, and construct a real-valued input with log-magnitude and normalized phase:
\begin{equation}
    X = \big[ \log |Z|,\ \Re\{Z\} / |Z|,\ \Im\{Z\} / |Z| \big] \in \mathbb{R}^{3 \times F \times T}, 
\end{equation}
where $|\cdot|$ denotes magnitude, $\Re\{\cdot\}$ and $\Im\{\cdot\}$ denote the real and imaginary parts. 
The encoder contains three downsampling blocks and incorporates three key designs. First, a frequency-dependent subband representation backbone assigns different resolutions to different spectral regions. Second, Dual-Branch Spectrogram Sampling (DBSS) controls sampling-induced aliasing while preserving spectral structure through separated contour and detail modeling. Third, Staged Adaptive Polyphase Sampling (SAPS) performs input-adaptive sampling to capture localized spectral features. 
The resulting latent is discretized using grouped vector quantization~\cite{hificodec2023}, with groups aligned to the subband layout and greater quantization capacity assigned to perceptually important bands.
The decoder mirrors the encoder, and the entire model is trained end-to-end with objectives following FreqCodec~\cite{funcodec2024}.


\subsection{Frequency-Dependent Subband Backbone}

Musical information and its perceptual importance are distributed non-uniformly across frequency, motivating frequency-dependent spectrogram modeling.
MuseCodec therefore employs a subband backbone that assigns distinct downsampling ratios to spectral regions.
Each downsampling block partitions the input feature into low-, mid-, and high-frequency subbands, which are processed by dedicated branches with subband-specific ratios, inspired by SCNet’s sparse sampling design~\cite{scnet2024}. DBSS with SAPS is used as the core downsampling operator, after which the subband features are concatenated and fused by convolution. 
Across blocks, MuseCodec progressively increases compression while preserving higher resolution in perceptually and musically important regions. In the first block, subbands are divided at approximately 3.4~kHz and 11~kHz, with frequency downsampling ratios of $1$, $2$, and $4$ for low-, mid-, and high-frequency bands, while temporal resolution is preserved. Later blocks introduce temporal downsampling and stronger frequency reduction, but maintain higher capacity for lower and middle frequency regions. In the final block, the low–mid boundary is shifted to approximately 0.8~kHz, concentrating capacity on bass and fundamental-frequency regions while compressing higher regions more aggressively. 

\begin{figure}[t]
    \centering
    \includegraphics[width=1.0\columnwidth]{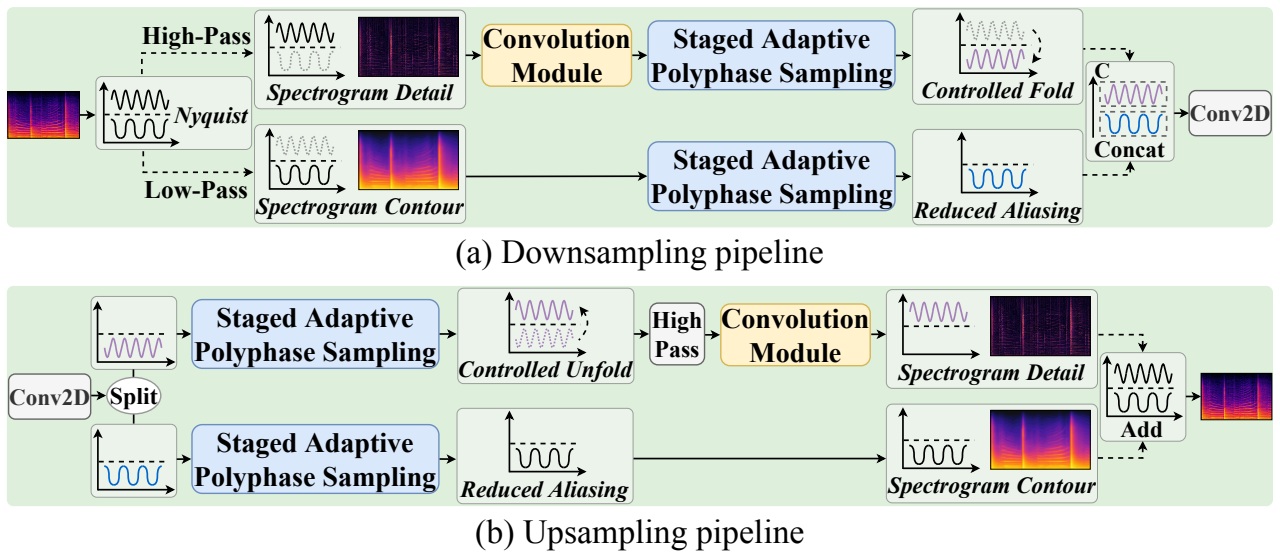}
    \caption{Dual-Branch Spectrogram Sampling.}
    \label{fig:DBSS}
\end{figure}

\subsection{Dual-Branch Spectrogram Sampling}

Aggressive spectrogram downsampling creates a tension between aliasing control and detail preservation.
Insufficient control may fold fine details into lower feature frequencies and distort the underlying spectral contour, whereas stronger low-pass filtering may suppress important musical details.
To address this trade-off, we propose Dual-Branch Spectrogram Sampling (DBSS), which separates low-frequency contour modeling from detail modeling, as illustrated in Fig.\ref{fig:DBSS}.

\subsubsection{Downsampling}
Given an input feature $X$ and downsampling ratios $(s_F, s_T)$ along the frequency and time axes, DBSS first forms an approximate decomposition: 
\begin{equation}
    X_{\text{lp}} = \mathcal{L}_{s_F,s_T}(X), \quad X_{\text{hp}} = X - X_{\text{lp}},
\end{equation}
where $\mathcal{L}_{s_F,s_T}(\cdot)$ denotes a finite low-pass filter that reduces components above the Nyquist limit associated with the ratios. Here, frequency refers to the information frequency of the feature map.
The low-pass component $X_{\text{lp}}$ is downsampled using SAPS. 
By attenuating components above the reduced Nyquist limits before sampling, this branch reduces aliasing and provides a stable representation of spectral contour.
The high-pass component $X_{\text{hp}}$ contains fine-grained details that may otherwise be attenuated or folded into the spectral contour.
It is first processed by a convolutional module~\cite{conformer2020} to enhance local structure and robustness to resolution reduction, and is then sampled with SAPS. 
Unlike the low-pass branch, this branch does not seek strict anti-aliasing.
It preserves detail-related information through a separate pathway, preventing its folded components from being directly mixed with the contour before fusion.
The two branches are concatenated along the channel dimension and fused by convolution.
This formulation retains complementary contour and detail cues within the fused representation in a structurally separated way for decoder-side reconstruction.

\subsubsection{Upsampling}
The decoder applies a corresponding procedure. 
The fused representation is projected and split into two branches.
The low-pass branch is stably upsampled to reconstruct the spectral contour.
When upsampling the high-pass branch, unfolding occurs as a consequence of prior folding. Since this branch contains separated high-frequency details, the unfolding remains largely uncontaminated from cross-branch interference. The unfolded representation therefore provides an estimate of fine-grained details to be restored.
To refine this estimate, a high-pass filter is applied to remove spurious low-frequency components, followed by a convolutional module to restore local structures. The final feature is obtained by combining two branches through element-wise addition. 
DBSS thus turns spectrogram sampling from a single implicit operation into a structured process with a better balance between aliasing control and detail preservation.

\subsection{Staged Adaptive Polyphase Sampling}

Music spectrograms contain localized time-frequency patterns, such as transients and sparse high-frequency details. Fixed-phase strided sampling may miss such structures when they shift relative to the sampling grid. To reduce such shift sensitivity, we propose Staged Adaptive Polyphase Sampling (SAPS), inspired by prior work~\cite{chaman2021truly} and tailored to music spectrogram modeling.

\begin{figure}[t]
    \centering
    \includegraphics[width=1.0\columnwidth]{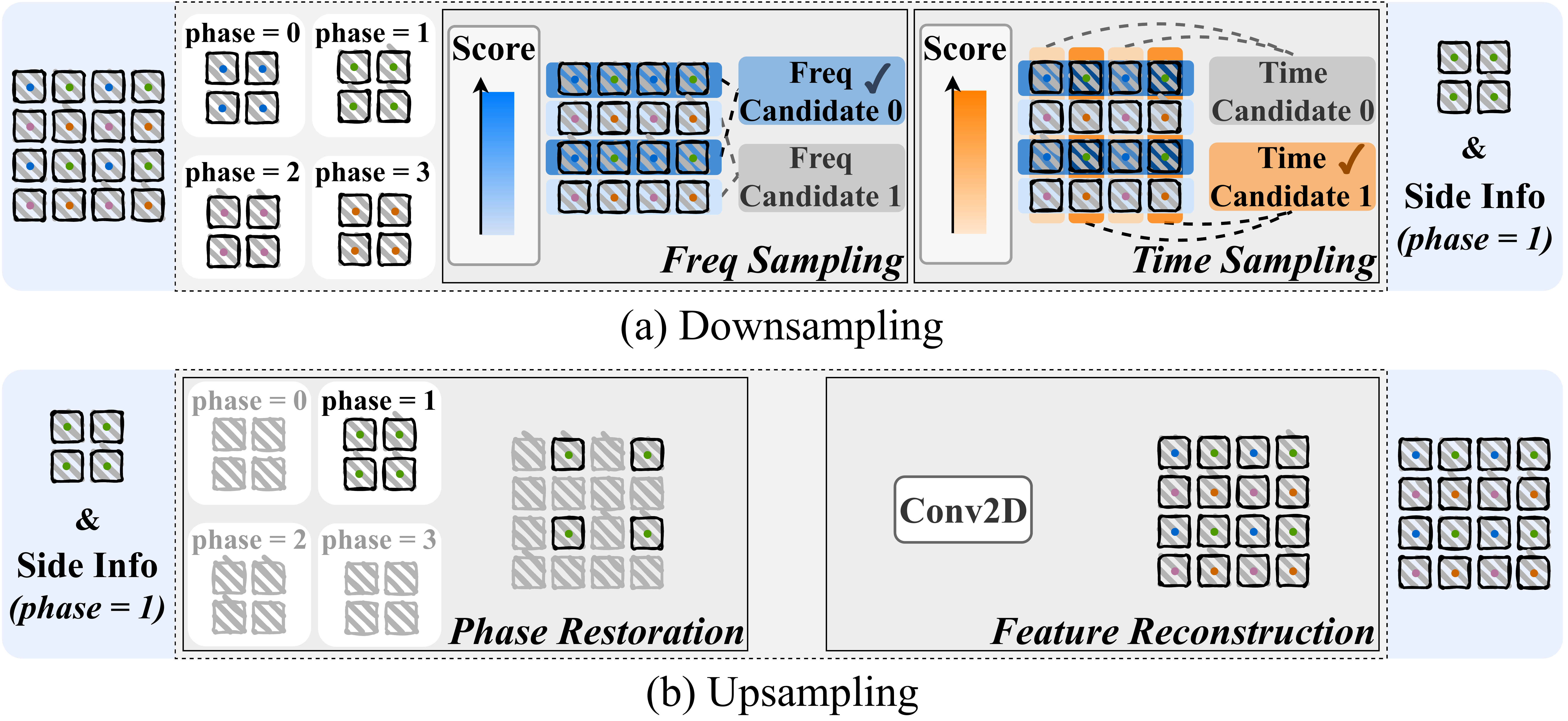}
    \caption{Staged Adaptive Polyphase Sampling for a $4\times4$ feature map with stride-2 sampling along both axes.}
    \label{fig:SAPS}
\end{figure}

\subsubsection{Staged Adaptive Sampling Phase Selection}
As illustrated in Fig.\ref{fig:SAPS}, for downsampling ratios $(s_F, s_T)$, SAPS selects sampling phases, defined as the offsets of the sampling grid, independently along the frequency and time axes. 
This axis-wise design reflects the different structural characteristics of musical information along the two dimensions. 
For ratios larger than 2, SAPS decomposes sampling into a sequence of stride-2 stages and selects phases progressively on intermediate feature maps, avoiding a single large-stride decision. 
At each stage, candidate phase $p$ along axis $a\in\{F,T\}$ is evaluated using a multi-objective criterion:
\begin{multline}
    S^{(a)}_{p} 
    =  
    w_{\text{en}}^{(a)} \|\tilde{X}^{(a)}_{p}\|_2
    - w_{\text{hp}}^{(a)} \|\tilde{X}^{(a)}_{p} - \mathcal{L}_p(\tilde{X}^{(a)}_{p})\|_2 \\
    + w_{\nabla}^{(a)} \|\partial_a \tilde{X}^{(a)}_{p}\|_1
    - w_{\text{coh}}^{(a)} \, (|p - p_{\text{ref}}|),
\end{multline}
where $\tilde{X}^{(a)}_{p}$ denotes the feature sampled with phase $p$, $\mathcal{L}_{p}(\cdot)$ denotes a low-pass filter, $\partial_a$ is a first-order finite difference, and $p_{\mathrm{ref}}$ is the phase selected at the preceding stage.
This criterion balances energy retention, suppression of unstable high-frequency variation, preservation of local structure, and inter-stage phase consistency.
The phase with the highest score is selected.
The weights are further set by subband to accommodate frequency-dependent spectral characteristics.

\subsubsection{Phase Restoration}
SAPS records the selected phases to restore the sampling grid in the decoder. For a ratio $s_{(a)}$, the binary phase decisions across stages can be combined as: 
\begin{equation}
    p_{(a)} = \sum_{j=0}^{J-1} b_j 2^j,
    \qquad
    J=\log_2 s_{(a)},
\end{equation}
where $b_j \in \{0,1\}$ denotes the selected phase at stage $j$. 
The axis-wise phase indices are combined into a single index $p=p_F s_T+p_T$.
During upsampling, features are placed on the grid specified by the recorded phases, with zeros elsewhere, followed by convolutional refinement.
This enables inversion of the adaptive sampling, while incurring negligible bitrate overhead. 
SAPS thus provides input-adaptive and phase-restorable sampling, reducing shift sensitivity and improving the preservation of localized spectral structures.

\begin{table*}[!t]
\centering
{
\small
\setlength{\tabcolsep}{1mm}

\begin{tabular}{c|c|ccc|cccccc}

\toprule[0.03cm]

\textbf{Dataset} & \textbf{Model} & \textbf{\makecell{Bitrate\\(kbps)}} & \textbf{\makecell{Frame\\Rate (fps)}} & \textbf{\makecell{Params\\(M)}} & \textbf{FAD$_\infty$ ($\downarrow$)} & \textbf{MS-STFT ($\downarrow$)} & \textbf{MS-Mel ($\downarrow$)} & \textbf{LSD ($\downarrow$)} & \textbf{ViSQOL ($\uparrow$)} & \textbf{MUSHRA ($\uparrow$)} \\

\midrule[0.02cm]

\multirow{20}{*}{iCH} & Ground Truth & \textbackslash{} & \textbackslash{} & \textbackslash{} & 0.000 & 0.000 & 0.000 & 0.000 & 5.000 & 95.02$_{\pm 1.32}$ \\
\cmidrule(lr){2-11}
 & \multicolumn{10}{c}{Bitrate \textasciitilde{}32 kbps} \\
\cmidrule(lr){2-11}
 & Opus & 32.00 & 50.00 & \textbackslash{} & 0.165 & 0.935 & 0.293 & 6.973 & 4.471 & 91.60$_{\pm 1.78}$ \\
\cmidrule(lr){2-11}
 & \multicolumn{10}{c}{Bitrate \textasciitilde{}16 kbps} \\
\cmidrule(lr){2-11}
 & Opus & 16.00 & 50.00 & \textbackslash{} & 0.204 & 1.120 & 0.403 & 8.238 & 4.137 & 78.11$_{\pm 1.94}$ \\
 & EnCodec & 16.54 & 183.75 & 16.56 & 0.338 & 1.453 & 0.438 & 8.211 & 4.132 & 61.53$_{\pm 1.34}$ \\
 & HILCodec & 16.54 & 183.75 & 9.57 & 0.071 & 0.976 & 0.375 & 7.450 & 4.469 & 87.53$_{\pm 2.11}$ \\
  & FreqCodec & 15.68 & 87.13 & 20.23 & 0.166 & 0.956 & 0.444 & 7.504 & \underline{4.475} & 79.63$_{\pm 1.80}$ \\
  & BSCodec & 15.50 & 172.27 & 101.23 & 0.244 & 1.080 & 0.490 & 7.917 & 4.209 & 77.21$_{\pm 2.41}$ \\
 & DAC & 15.50 & 172.27 & 73.24 & 0.050 & \underline{0.873} & \underline{0.309} & \underline{7.301} & 4.338 & \underline{91.07$_{\pm 1.77}$} \\
 & Pupu-Codec & 15.50 & 172.27 & 116.92 & \underline{0.040} & 0.946 & 0.349 & 7.671 & 4.065 & 89.58$_{\pm 1.98}$ \\
 & \textbf{MuseCodec} & 15.46 & 10.89 & 65.70 & \textbf{0.039} & \textbf{0.791} & \textbf{0.268} & \textbf{6.111} & \textbf{4.618} & \textbf{92.96$_{\pm 1.54}$} \\

\cmidrule(lr){2-11}
 & \multicolumn{10}{c}{Bitrate \textasciitilde{}8 kbps} \\
\cmidrule(lr){2-11}
 & EnCodec & 9.19 & 183.75 & 16.56 & 0.426 & 1.497 & 0.493 & 8.360 & 4.029 & 54.18$_{\pm 2.17}$ \\
 & HILCodec & 8.61 & 183.75 & 9.57 & 0.145 & 1.124 & 0.457 & 7.771 & 4.295 & 81.09$_{\pm 1.97}$ \\
  & FreqCodec & 8.71 & 87.13 & 20.23 & 0.199 & 1.000 & 0.470 & 7.737 & \underline{4.382} & 75.11$_{\pm 2.01}$ \\
  & BSCodec & 8.79 & 172.27 & 101.43 & 0.240 & 1.208 & 0.573 & 8.270 & 4.006 & 70.92$_{\pm 2.93}$ \\
 & DAC & 9.19 & 172.27 & 73.24 & \underline{0.069} & \underline{0.947} & \underline{0.383} & \underline{7.657} & 4.187 & \underline{87.60$_{\pm 1.82}$} \\
 & Pupu-Codec & 8.61 & 172.27 & 116.92 & 0.074 & 1.023 & 0.440 & 8.029 & 3.930 & 85.64$_{\pm 1.42}$ \\
 & \textbf{MuseCodec} & 8.49 & 10.89 & 65.70 & \textbf{0.039} & \textbf{0.876} & \textbf{0.331} & \textbf{6.368} & \textbf{4.519} & \textbf{90.62$_{\pm 1.25}$} \\

\midrule[0.02cm]

\multirow{20}{*}{FMA} & Ground Truth & \textbackslash{} & \textbackslash{} & \textbackslash{} & 0.000 & 0.000 & 0.000 & 0.000 & 5.000 & 93.91$_{\pm 1.67}$ \\
\cmidrule(lr){2-11}
 & \multicolumn{10}{c}{Bitrate \textasciitilde{}32 kbps} \\
\cmidrule(lr){2-11}
 & Opus & 32.00 & 50.00 & \textbackslash{} & 0.096 & 1.334 & 0.396 & 6.106 & 4.485 & 90.16$_{\pm 2.14}$ \\
\cmidrule(lr){2-11}
 & \multicolumn{10}{c}{Bitrate \textasciitilde{}16 kbps} \\
\cmidrule(lr){2-11}
 & Opus & 16.00 & 50.00 & \textbackslash{} & 0.122 & 1.526 & 0.523 & 7.273 & 4.205 & 82.87$_{\pm 1.06}$ \\
 & EnCodec & 16.54 & 183.75 & 16.56 & 0.196 & 1.169 & 0.483 & 7.290 & 4.108 & 63.44$_{\pm 2.06}$ \\
 & HILCodec & 16.54 & 183.75 & 9.57 & 0.049 & 1.176 & 0.436 & 6.695 & \underline{4.344} & 88.93$_{\pm 1.87}$ \\
  & FreqCodec & 15.68 & 87.13 & 20.23 & 0.200 & 1.144 & 0.519 & 6.868 & 4.223 & 81.54$_{\pm 1.72}$ \\
  & BSCodec & 15.50 & 172.27 & 101.23 & 0.132 & 1.182 & 0.503 & 7.268 & 4.177 & 76.16$_{\pm 2.01}$ \\
 & DAC & 15.50 & 172.27 & 73.24 & 0.042 & \underline{0.980} & \underline{0.333} & \underline{6.542} & 4.310 & \underline{90.33$_{\pm 1.98}$} \\
 & Pupu-Codec & 15.50 & 172.27 & 116.92 & \underline{0.039} & 1.008 & 0.363 & 6.738 & 4.160 & 89.69$_{\pm 2.22}$ \\
 & \textbf{MuseCodec} & 15.46 & 10.89 & 65.70 & \textbf{0.037} & \textbf{0.905} & \textbf{0.324} & \textbf{5.747} & \textbf{4.488} & \textbf{93.62$_{\pm 1.50}$} \\

\cmidrule(lr){2-11}
 & \multicolumn{10}{c}{Bitrate \textasciitilde{}8 kbps} \\
\cmidrule(lr){2-11}
 & EnCodec & 9.19 & 183.75 & 16.56 & 0.249 & 1.213 & 0.534 & 7.443 & 4.000 & 58.00$_{\pm 2.09}$ \\
 & HILCodec & 8.61 & 183.75 & 9.57 & 0.099 & 1.315 & 0.531 & 7.070 & \underline{4.128} & 83.09$_{\pm 1.99}$ \\
  & FreqCodec & 8.71 & 87.13 & 20.23 & 0.224 & 1.197 & 0.553 & 6.987 & 4.127 & 77.99$_{\pm 1.04}$ \\
  & BSCodec & 8.79 & 172.27 & 101.43 & 0.152 & 1.286 & 0.581 & 7.577 & 3.826 & 65.18$_{\pm 2.17}$ \\
 & DAC & 9.19 & 172.27 & 73.24 & \underline{0.065} & \underline{1.102} & \underline{0.438} & \underline{6.973} & 4.103 & \underline{87.29$_{\pm 2.30}$} \\
 & Pupu-Codec & 8.61 & 172.27 & 116.92 & 0.080 & 1.117 & 0.467 & 7.116 & 3.982 & 85.27$_{\pm 1.38}$ \\
 & \textbf{MuseCodec} & 8.49 & 10.89 & 65.70 & \textbf{0.059} & \textbf{1.025} & \textbf{0.416} & \textbf{6.013} & \textbf{4.320} & \textbf{90.38$_{\pm 1.76}$} \\

\bottomrule[0.03cm]

\end{tabular}
}
\caption{Evaluation of music compression on the internal Chinese (iCH) and FMA datasets. MUSHRA scores are reported with 95\% confidence intervals. Best and second-best results are marked in bold and underline.}
\label{tab:compression}
\end{table*}

\section{Proposed MuseGen}

MuseGen exploits the learned representations for music generation.
We freeze MuseCodec encoder and quantizer as a tokenizer and organize the token space as $Y \in \mathbb{Z}^{B \times K \times F \times T}$, where $K$, $F$, and $T$ denote quantization depth, latent frequency, and time. 
Because SAPS side information is incompatible to generative modeling, we simplify the decoder by replacing SAPS upsampling with transposed convolutions.

\subsection{3D Structured Semi-Autoregressive Generation}

MuseGen follows the transformer architecture of MusicGen~\cite{musicgen2023}.
To exploit spectral structure without prohibitive modeling complexity, we propose 3D Structured Semi-Autoregressive Generation (3D-SSG), which structures token prediction according to dependencies across frequency, time, and quantization depth. 
Tokens are generated group-wise from low- to high-frequency, following the subband layout and aligning higher-frequency generation with lower-frequency structural information. 
In each group, generation is decomposed into an anchor pass over the first quantization layer and a completion pass over the remaining layers. 
For the anchor pass, we extend the delay pattern~\cite{musicgen2023} to the time–frequency grid. Let $\Omega = \{(f,t)\}$ denote the set of all time-frequency indices. A generation pattern is defined as a sequence of disjoint subsets $\{\mathcal{P}_s\}$. 
We define a subset in the time–frequency delay pattern as: 
\begin{equation}
    \mathcal{P}_s = \{(f,t) \mid f + t = s\}, \quad s=0, \ldots, S-1.
\end{equation}
At each step $s$, all tokens indexed by $\mathcal{P}_s$ are predicted in parallel, conditioned on previously generated tokens at indices $\mathcal{P}_{<s}$, i.e., previous temporal and lower frequency neighbors, enabling coherent modeling of temporal continuity and harmonic structure. 
The number of generation steps $S$ is $F+T-1$. 
Given anchor tokens, the completion pass extends the time-frequency delay pattern to the full token space. At each step $s$, it generates all tokens $\{(k,f,t) \mid (f,t) \in \mathcal{P}_s,\ k=2,\ldots,K\}$ in parallel, conditioned on the anchor at $(1,f,t)$, as well as on previously generated tokens. 
The anchor provides a strong local basis, supporting reliable parallel completion.
Since completion at step $s$ only requires anchors from the same step, the two passes are further interleaved with a one-step offset. 
Let $\mathcal{P}_s^{(1)}$ denote the anchor prediction and $\mathcal{P}_s^{(2)}$ the completion. The generation subset at step $s$ is defined as:
\begin{equation}
    \mathcal{G}_s =
    \big( \mathcal{P}_{s-1}^{(2)},\ \mathcal{P}_s^{(1)} \big),
    \quad s=1,\ldots,S-1,
\end{equation}
with $\mathcal{G}_0=\mathcal{P}_0^{(1)}$ and $\mathcal{G}_{S}=\mathcal{P}_{S-1}^{(2)}$. 
Thus, the full $K\times F\times T$ token structure is generated in only $F+T$ steps.

\begin{table*}[t]
\centering
{
\small
\setlength{\tabcolsep}{1mm}
\begin{tabular}{c|ccc|cccc|ccc}
\toprule
\textbf{Model} & \textbf{\makecell{Params\\(M)}} & \textbf{RTF} & \textbf{\makecell{Generation\\Steps}} & \textbf{FAD$_\infty$ ($\downarrow$)} & \textbf{KID ($\downarrow$)} & \textbf{Density ($\uparrow$)} & \textbf{Coverage ($\uparrow$)} & \textbf{PAQ ($\uparrow$)} & \textbf{REL}$_\text{audio}$\textbf{ ($\uparrow$)} & \textbf{REL}$_\text{text}$\textbf{ ($\uparrow$)} \\
\midrule
MusicGen & \textbf{420.37} & 1.391 & 504 & 0.363 & 1.415 & 0.163 & 0.261 & \textbf{86.08$_{\pm1.77}$} & 82.30$_{\pm1.96}$ & 83.34$_{\pm1.71}$ \\

\textbf{MuseGen} & 522.14 & \textbf{1.179} & \textbf{456} & \textbf{0.200} & \textbf{0.675} & \textbf{0.619} & \textbf{0.693} & 85.46$_{\pm2.03}$ & \textbf{85.40$_{\pm1.83}$} & \textbf{85.04$_{\pm1.60}$} \\

\bottomrule
\end{tabular}
}
\caption{Evaluation of text-guided music continuation generation. Generation steps denote the number of autoregressive steps required by each model. PAQ denotes perceived audio quality. REL$_{\text{audio}}$ and REL$_{\text{text}}$ denote audio- and text-prompt relevance. }
\label{tab:generation}
\end{table*}

\section{Experiments}

\subsection{Experimental Setup}

\subsubsection{Datasets}
For music compression, we use a 207.61-hour multilingual music corpus constructed from FMA~\cite{fma2017} and an internal Chinese music dataset. 
The internal data complement the limited availability of large-scale public Chinese music corpora and broaden multilingual coverage.
For generation, we use JamendoMaxCaps~\cite{jamendomaxcaps2025}, a 20k-hour large-scale music-caption dataset.
All audio is downmixed to mono and resampled to 44.1~kHz. 

\subsubsection{Implementation Details}
MuseCodec is implemented on FreqCodec~\cite{funcodec2024}.
STFT uses window and hop lengths of 2048 and 512.
Frequency downsampling ratios are $[1,2,4]$, $[2,4,8]$, and $[4,8,8]$ for low-, mid-, and high-frequency subbands across three blocks, with temporal ratios of $[1,2,4]$ across blocks. 
Low- and high-frequency subbands each use one quantization group, while the wider mid-frequency subband uses two.
With 1024-entry codebooks, quantization depths are $[7,8,7,5]$ and $[4,4,4,3]$ for 15.46~kbps and 8.49~kbps. SAPS adds 26 bits per sequence. 
MuseGen is implemented on MusicGen~\cite{musicgen2023} with \texttt{small} configuration and uses 15.46~kbps MuseCodec.

\subsubsection{Baselines}
For compression, we compare with EnCodec~\cite{encodec2022}, DAC~\cite{dac2023}, HILCodec~\cite{hilcodec2024}, FreqCodec~\cite{funcodec2024}, Pupu-Codec~\cite{pupucodec2025}, and BSCodec~\cite{wang2026bscodec}, all retrained on the same datasets with comparable bitrate settings.
Opus~\cite{opus2012} is included as a traditional baseline.
We compare MuseGen with MusicGen~\cite{musicgen2023} under text-guided music continuation with a 3-second audio prompt and a text prompt.

\begin{figure}[t]
    \centering
    \includegraphics[width=1.0\columnwidth]{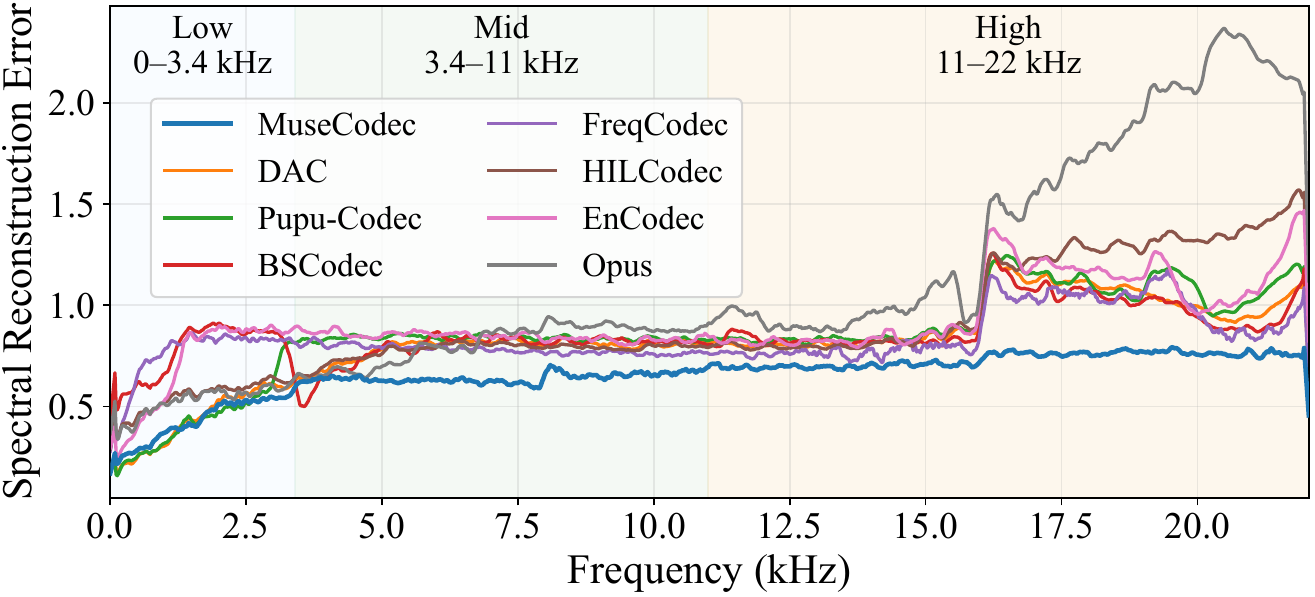}
    \caption{Frequency-wise averaged spectral reconstruction error at approximately 16~kbps. }
    \label{fig:reconerror}
\end{figure}

\begin{figure}[t]
    \centering
    \includegraphics[width=1.0\columnwidth]{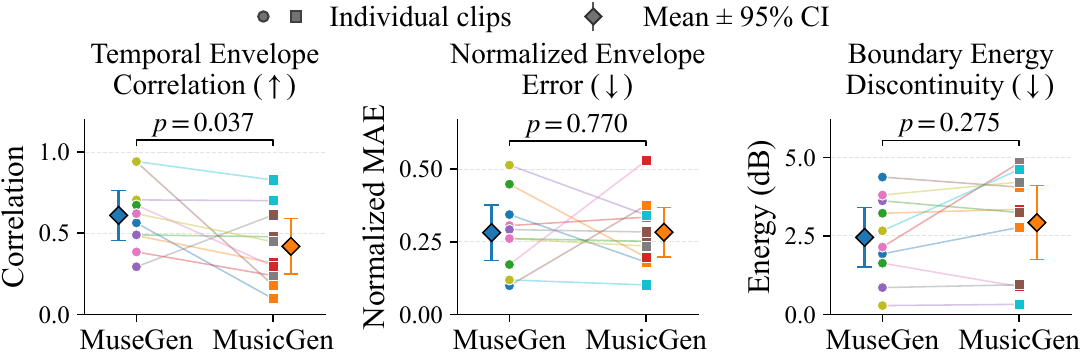}
    \caption{Generation dynamics consistency analysis between generated and reference continuations with paired Wilcoxon signed-rank tests. Lines connect results on the same prompt.}
    \label{fig:gendynamics}
\end{figure}

\subsubsection{Evaluation Metrics}
Compression is evaluated using FAD$_\infty$~\cite{fadinf2024}, MS-STFT, MS-Mel, LSD, and ViSQOL~\cite{visqol2020}. We further conduct MUSHRA listening tests~\cite{mushra2018} and analyze reconstructed spectrograms and frequency-wise errors. 
Generation is evaluated following VERSA~\cite{versa2025} using FAD$_\infty$, KID, Density, and Coverage, together with subjective ratings of audio quality and audio- and text-prompt relevance. 
We also analyze the dynamics of generated continuations.

\begin{table*}[t]
\centering
{
\small
\setlength{\tabcolsep}{1mm}
\begin{tabular}{c|cccc|ccccc}
\toprule
\textbf{Model} & \textbf{\makecell{Subband\\Backbone}} & \textbf{SAPS} & \textbf{GVQ} & \textbf{DBSS} & \textbf{FAD$_\infty$ ($\downarrow$)} & \textbf{MS-STFT ($\downarrow$)} & \textbf{MS-Mel ($\downarrow$)} & \textbf{LSD ($\downarrow$)} & \textbf{ViSQOL ($\uparrow$)} \\
\midrule
Codebase (\textit{FreqCodec}) & \textbackslash{} & \textbackslash{} & \textbackslash{} & \textbackslash{} & 0.217 & 1.497 & 0.510 & 7.243 & 4.259 \\
\midrule
\multicolumn{10}{l}{\textit{Ablation on Subband Backbone}} \\
\midrule
+ subband backbone & $\bullet$ & \textbackslash{} & \textbackslash{} & \textbackslash{} & 0.161 & 1.163 & 0.410 & 7.080 & 4.482 \\
\midrule
\multicolumn{10}{l}{\textit{Ablation on SAPS}} \\
\midrule
+ APS & \checkmark & $\bullet$ & \textbackslash{} & \textbackslash{} & 0.184 & 1.176 & 0.432 & 7.219 & 4.397 \\
+ LPF & \checkmark & $\bullet$ & \textbackslash{} & \textbackslash{} & 0.173 & 0.998 & 0.417 & 7.159 & 4.449 \\
+ TLPF & \checkmark & $\bullet$ & \textbackslash{} & \textbackslash{} & 0.150 & 0.976 & 0.386 & 7.285 & 4.416 \\
+ SAPS & \checkmark & $\bullet$ & \textbackslash{} & \textbackslash{} & 0.129 & 0.930 & 0.398 & 6.969 & 4.510 \\
\midrule
\multicolumn{10}{l}{\textit{ Ablation on GVQ}} \\
\midrule
+ GVQ & \checkmark & \checkmark & $\bullet$ & \textbackslash{} & 0.126 & 0.917 & 0.331 & 6.879 & 4.513 \\
\midrule
\multicolumn{10}{l}{\textit{Ablation on DBSS}} \\
\midrule
+ DBSS (\textit{MuseCodec}) & \checkmark & \checkmark & \checkmark & $\bullet$ & 0.092 & 0.877 & 0.309 & 6.606 & 4.563 \\
\midrule
\multicolumn{10}{l}{\textit{Ablation on Simplified Decoder for Generation}} \\
\midrule
with simplified decoder & \checkmark & $\bullet$ & \checkmark & \checkmark & 0.099 & 0.892 & 0.311 & 6.624 & 4.549 \\
\bottomrule
\end{tabular}
}
\caption{Ablation study of MuseCodec on the iCH at 15.46~kbps. 
$\checkmark$ indicates the component is included, and $\bullet$ denotes the component under evaluation in each ablation stage.}
\label{tab:ablation_codec}
\end{table*}

\subsection{Evaluation of Music Compression Performance}

Table~\ref{tab:compression} reports music compression results. MuseCodec achieves the best overall performance across datasets and bitrate settings. Notably, MuseCodec at 15.46~kbps outperforms 32~kbps Opus across all metrics.
It also retains a compact temporal organization and a moderate parameter count.
The frequency-wise reconstruction analysis in Fig.\ref{fig:reconerror} reveals a trade-off in existing frequency-aware methods: gains in high-frequency reconstruction can coincide with weaker low-frequency fidelity and perceptual quality than strong waveform-domain codecs. 
This indicates that explicit frequency or multi-band modeling alone is insufficient without accounting for the non-uniform musical and perceptual importance across frequency.
MuseCodec mitigates this trade-off.
As shown in Fig.\ref{fig:spectrorecon}, it better preserves transients and harmonic structures, while Fig.\ref{fig:reconerror} shows low-frequency performance comparable to the strongest baselines and substantially lower mid- and high-frequency error.
These results demonstrate the complementary roles of frequency-dependent and structure-preserving modeling in maintaining both perceptually important content and spectral details.

\subsection{Evaluation of Music Generation Performance}

Table~\ref{tab:generation} reports the music generation results. Despite modeling a three-dimensional token space, MuseGen achieves stronger objective distributional performance with fewer generation steps and a lower real-time factor. 
Subjective evaluation further shows higher audio-prompt and text-prompt relevance, indicating improved continuation coherence and semantic controllability.
Its perceived audio quality remains competitive, showing that 3D-SSG maintains comparable quality despite the increased complexity of modeling such spectral token space.
Overall, MuseGen provides a favorable balance among perceived quality, coherence, and efficiency.
Fig.\ref{fig:gendynamics} further evaluates generation dynamics consistency.
MuseGen more closely preserves the musical progression implied by the audio prompt, demonstrating the benefit of exploiting spectral organization in generative modeling.

\subsection{Ablation Study}

We conduct ablation studies on MuseCodec, which provides the representation used for both compression and generation.
Table~\ref{tab:ablation_codec} reports the results. Starting from FreqCodec~\cite{funcodec2024}, adding the frequency-dependent subband backbone consistently improves reconstruction quality, confirming the benefit of allocating resolution according to the non-uniform distribution of musical information. Under this backbone, we compare different sampling strategies. APS~\cite{chaman2021truly}, LPF~\cite{zhang2019making}, and TLPF~\cite{tlpf2021} bring partial improvements, while SAPS achieves a better overall trade-off, demonstrating the importance of staged and musically adaptive sampling designs. Subband-aligned GVQ further improves performance. Finally, adding DBSS gives the best overall results, validating that separating contour-preserving and detail-preserving pathways improves spectrogram fidelity.
We also evaluate the generation-compatible decoder used by MuseGen. Its minor degradation shows that the learned tokens remain robust, making them practical for generative modeling. 

\section{Conclusion}

We proposed a music representation learning framework with frequency-dependent and structure-preserving spectrogram modeling.
It adapts resolution and capacity across frequency while preserving spectral contours, fine details, and localized structures through aliasing-controlled and input-adaptive sampling, forming spectrally expressive music representations. 
It further structures generation around the spectral dependencies of the learned representations, enabling efficient and coherent generative modeling.
Experiments demonstrate state-of-the-art music reconstruction, together with strong generation performance.
More broadly, this work shows that aligning representation learning and generative modeling with the time-frequency structures of music provides a principled foundation for stronger music intelligence.

\appendix

\setcounter{secnumdepth}{2}

\clearpage
\twocolumn[
    \begin{center}
        {\LARGE\bfseries Supplementary Material\par}
    \end{center}
    \vspace{2em}
]

\section{Additional Details of MuseCodec}

\subsection{Overall Architecture}

\begin{figure}[t]
  \centering
  \includegraphics[width=1.0\columnwidth]{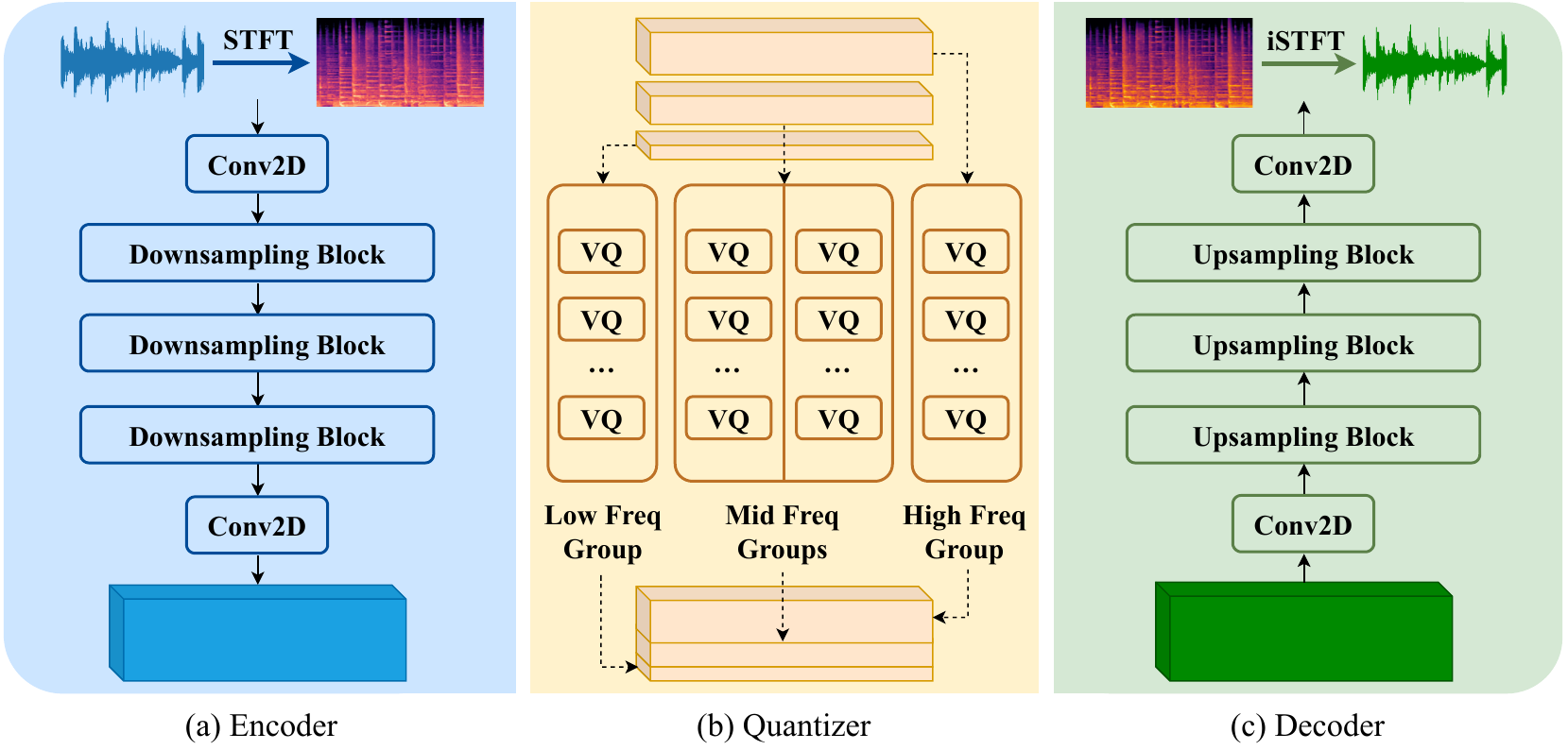}
  \caption{Architecture of MuseCodec. (a) Encoder: the input waveform is transformed into a time-frequency representation and progressively downsampled. (b) Quantizer: the latent representation is partitioned into subbands and discretized. (c) Decoder: the dequantized representation is progressively upsampled and converted back to waveform.}
  \label{fig:overview}
\end{figure}

\begin{figure}[t]
    \centering
    \includegraphics[width=1.0\columnwidth]{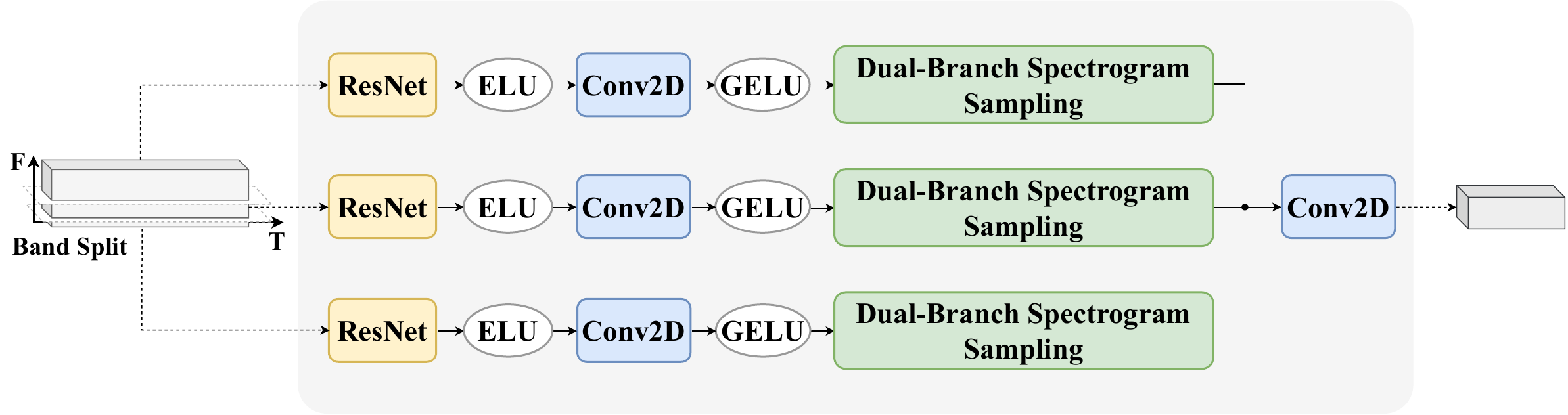}
    \caption{Structure of a single downsampling block in MuseCodec. Subbands are processed by dedicated branches with frequency-dependent downsampling ratios, followed by feature concatenation and convolutional fusion.}
    \label{fig:subbandbackbone}
\end{figure}

Fig.\ref{fig:overview} illustrates the complete architecture of MuseCodec.
The framework follows an encoder-quantizer-decoder structure operating directly on time-frequency representations.
Given an input waveform, a Short-Time Fourier Transform (STFT) first converts the signal into a three-channel spectrogram representation consisting of log-magnitude and normalized real and imaginary phase components, as described in the main paper.
The encoder progressively compresses the input through three downsampling blocks.
As illustrated in Fig.\ref{fig:subbandbackbone}, each block adopts the proposed frequency-dependent subband representation backbone, where low-, mid-, and high-frequency regions are processed by dedicated branches with different downsampling ratios.
Within each branch, Dual-Branch Spectrogram Sampling (DBSS) with Staged Adaptive Polyphase Sampling (SAPS) serves as the core downsampling operator, preserving both spectral contours and fine-grained localized details during aggressive resolution reduction.
Subband features are concatenated along the frequency dimension and fused by convolution.
The resulting latent representation is discretized through subband-aligned grouped vector quantization.
Finally, the decoder mirrors the encoder architecture.
The quantized latent is progressively reconstructed through corresponding upsampling blocks, followed by inverse STFT to synthesize the waveform.

\subsection{Subband-Aligned Grouped Vector Quantization}

The encoder output is discretized using grouped vector quantization (GVQ)~\cite{hificodec2023}. 
To align with the proposed subband representation, the latent feature is partitioned according to the final-stage subband layout.
Specifically, the low- and high-frequency subbands are each assigned a single quantization group, while the mid-frequency subband is further divided into two groups owing to its larger bandwidth and higher spectral variability.
In practice, the mid-frequency region is split into two groups of 6 and 7 frequency bins, corresponding approximately to a division around 2.9~kHz, further distinguishing lower- and higher-frequency components within this region~\cite{audiofrequency2021}.
The number of quantization layers is further adjusted across groups.
More quantization capacity is assigned to the low- and mid-frequency regions, while the high-frequency region uses fewer layers.
At the higher bitrate, the second group receives slightly more layers to enhance the representation of this spectral region. 

\subsection{Training Objectives}

MuseCodec is trained end-to-end using reconstruction, adversarial, and quantization objectives.
Following FreqCodec~\cite{funcodec2024}, waveform reconstruction is supervised by both a time-domain reconstruction loss $\mathcal{L}_{t}$ and a multi-scale frequency-domain reconstruction loss $\mathcal{L}_{f}$.
To improve perceptual quality, adversarial training is performed using a multi-scale STFT discriminator~\cite{encodec2022}, producing an adversarial loss $\mathcal{L}_{\mathrm{adv}}$ together with a feature matching loss $\mathcal{L}_{\mathrm{feat}}$ that stabilizes GAN optimization. Specifically, the discriminator uses three scales with window lengths of $[2048, 1024, 512]$.
A commitment loss $\mathcal{L}_{\mathrm{cm}}$ is additionally employed to encourage the encoder representations to remain close to their quantized counterparts.
The overall training objective is defined as: 
\begin{equation}
\mathcal{L}
=
\lambda_t \mathcal{L}_t
+
\lambda_f \mathcal{L}_f
+
\lambda_{\mathrm{adv}}\mathcal{L}_{\mathrm{adv}}
+
\lambda_{\mathrm{feat}}\mathcal{L}_{\mathrm{feat}}
+
\lambda_{\mathrm{cm}}\mathcal{L}_{\mathrm{cm}},
\end{equation}
where $\lambda_{(\cdot)}$ represents the corresponding weighting coefficients.
The loss weights are set to $\lambda_t=1.0$, $\lambda_f=1.0$, $\lambda_{\mathrm{adv}}=0.11$, $\lambda_{\mathrm{feat}}=11.11$, and $\lambda_{\mathrm{cm}}=1$.

\begin{figure*}[t]
    \centering
    \includegraphics[width=0.92\textwidth]{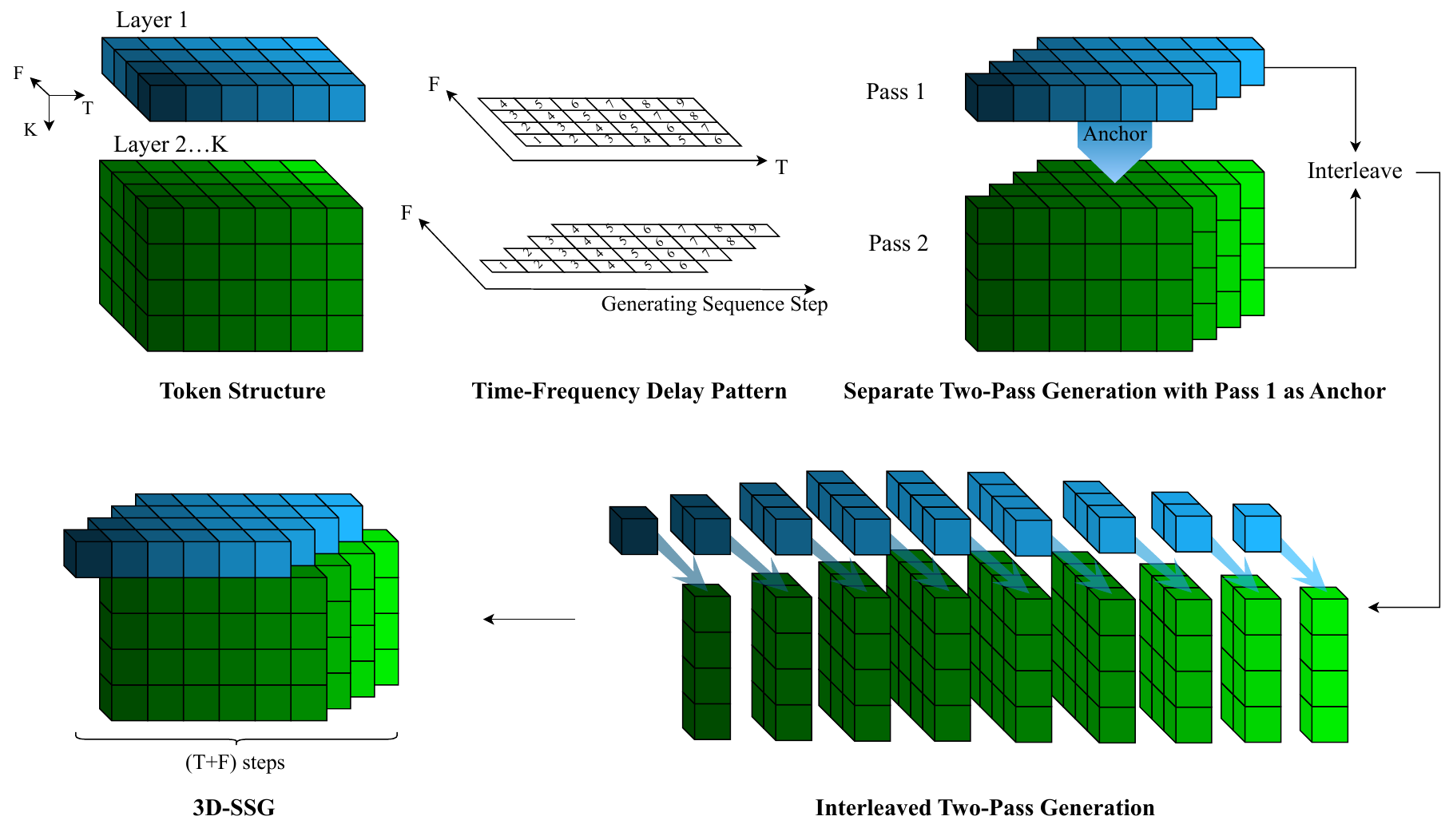}
    \caption{Visualization of the proposed 3D Structured Semi-Autoregressive Generation (3D-SSG). }
    \label{fig:3DSSG}
\end{figure*}

\subsection{Technical Origins and Methodological Contributions}

\subsubsection{Frequency-Dependent Subband Backbone.}
The subband backbone draws inspiration from the sparse sampling design of SCNet~\cite{scnet2024}, which processes different spectral regions with distinct sampling ratios for music source separation.
However, rather than directly adopting its architecture, MuseCodec redesigns the subband partitions and sampling architecture for high-fidelity music representation learning.
Unlike existing frequency-aware codecs that introduce frequency-dependent modeling primarily through selected components, such as quantization allocation~\cite{ng2025muffin}, parallel subband processing~\cite{wang2026bscodec}, or band-dependent channel capacity~\cite{he2026tqcodec}, MuseCodec establishes a stage-wise spectral hierarchy in which subband partitions, downsampling and upsampling ratios, and quantization capacity are jointly adapted according to the frequency-dependent characteristics of music.

\subsubsection{Dual-Branch Spectrogram Sampling.}
Conventional anti-aliasing methods primarily suppress components above the reduced Nyquist limit through low-pass filtering~\cite{zhang2019making,ribeiro2021convolutionalaliasing,vasconcelos2021impactaliasing}.
Although effective in controlling aliasing, such filtering may remove fine-grained information that is essential for high-fidelity music reconstruction.
DBSS is introduced in this work to address this trade-off through a novel dual-branch analysis and synthesis design.
DBSS explicitly separates contour-preserving and detail-preserving pathways, transforming the spectrogram sampling into a structured process with a better balance between aliasing control and detail preservation. 

\subsubsection{Staged Adaptive Polyphase Sampling.}
SAPS builds upon Adaptive Polyphase Sampling (APS)~\cite{chaman2021truly}, originally developed to improve the shift consistency of image-domain convolutional networks through input-adaptive phase selection.
Directly applying APS to music spectrograms, however, does not explicitly account for the distinct structural characteristics of audio signals or the challenges associated with aggressive resolution reduction required for compact representation learning.
SAPS extends APS through staged decomposition of large-stride sampling, axis-wise phase selection, and a music-oriented multi-objective criterion that balances energy retention, suppression of unstable high-frequency variation, local structure preservation, and inter-stage phase consistency.

Together, these designs address complementary aspects of music representation learning:
the subband backbone determines where representational resolution and capacity are allocated,
DBSS determines how contour and detail information are preserved during resolution changes,
and SAPS determines which sampling phases are selected according to the input structure.
Their integration establishes a unified frequency-dependent and structure-preserving representation learning framework.

\section{Additional Details of MuseGen}

\subsection{3D Structured Semi-Autoregressive Generation}

Fig.\ref{fig:3DSSG} illustrates the proposed 3D Structured Semi-Autoregressive Generation (3D-SSG).
Generation is performed group-wise following the quantization organization of MuseCodec, from low- to high-frequency groups, which reflects the tendency of higher-frequency details to build on lower-frequency musical structure.
The figure therefore visualizes the generation process for a single group.
Starting from the structured $K \times F \times T$ token space, where $K$, $F$, and $T$ denote the quantization depth, latent frequency, and frame dimensions, we separate the first quantization layer (blue) from the remaining layers (green). Unless otherwise specified, we refer to $F$ as group-specific in this section. 
The first layer forms an anchor representation responsible for fundamental structure prediction, while the remaining layers refine residual details conditioned on the anchor. This design prioritizes the most important layer for structure formation, providing a strong basis that makes subsequent prediction efficient and coherent.
For both the anchor and completion passes, we extend the delay pattern of MusicGen~\cite{musicgen2023} from a one-dimensional temporal sequence to the two-dimensional time-frequency grid, illustrated in the figure as the time-frequency delay pattern. 
The generation order is shown both on the original frequency-time grid and on a rearranged frequency-step view. This allows each step of prediction to depend on previously generated temporal and lower-frequency context while preserving parallelism within each subset. 
Given the generated anchors, the completion pass predicts the remaining quantization layers following the same pattern, with predictions parallelized across the remaining quantization layers.
Finally, the two passes are interleaved with a one-step offset.
Since completion at each step requires no anchor tokens beyond those generated at the corresponding anchor step, anchor prediction of the current step and completion of the previous step can be executed simultaneously.
Consequently, the complete $K \times F \times T$ token structure of one quantization group is generated in only $F+T$ steps.
The overall generation process repeats this procedure sequentially across frequency groups.

\subsection{Transformer Architecture}

MuseGen adopts the transformer decoder architecture of MusicGen~\cite{musicgen2023}, adapted to the proposed 3D-SSG.
At each generation step, tokens belonging to the current subset are embedded into a shared latent space, combined, and processed by a causal transformer decoder.
The resulting hidden states are mapped to logits through codebook-specific linear projections.
Although 3D-SSG interleaves anchor and completion during inference, the two passes remain separate prediction streams throughout training.
Teacher forcing strictly follows the dependency constraints defined by 3D-SSG: completion predictions are allowed to access only anchor tokens and previously completed subsets that would already be available during inference.
Consequently, the learned dependency structure is identical between training and autoregressive generation.
During inference, anchor prediction of the current step and completion of the previous step become conditionally independent.
We therefore stack the two streams along the batch dimension and process them simultaneously using the shared transformer decoder.
The hidden representations are subsequently separated and projected through their corresponding output heads.
This interleaving strategy reduces generation latency without changing the underlying dependency graph, allowing efficient inference while preserving generation quality.

\subsection{Conditioning Mechanism}

MuseGen supports external conditioning following prior codec-based music generation models~\cite{musicgen2023,magnet2024}.
Conditioning representations are encoded using pretrained encoders, such as T5~\cite{t52020} for textual prompts, and incorporated into the transformer decoder through cross-attention, while audio prompts are provided as prefix tokens in the structured token space.
In this work, we focus on text-guided music continuation, where generation is jointly conditioned on a short audio prompt and a high-level textual description.
The audio prompt provides local musical context and continuation guidance, while the textual condition controls higher-level semantic and stylistic attributes.
It is important to distinguish this external conditioning from the internal conditioning introduced by 3D-SSG.
The latter arises from structured dependencies across frequency, time, and quantization dimensions within the spectral token space, whereas external conditioning provides complementary musical and semantic guidance.
Together, these two forms of conditioning enable coherent continuation while preserving semantic controllability. 

\subsection{Technical Origins and Methodological Contributions}

The delay pattern introduced by MusicGen~\cite{musicgen2023} organizes predictions across time and quantization layers for waveform-domain codec tokens.
This design inspires the time-frequency delay pattern employed in the anchor pass of 3D-SSG.
However, the explicit frequency dimension of MuseCodec introduces an additional dependency axis, making direct application of conventional temporal token schedules insufficient for explicitly organizing spectral dependencies.
Rather than treating frequency bins as independent parallel streams or flattening the entire token space into a one-dimensional sequence, which would either substantially increase the sequence length or obscure the multidimensional dependencies, 3D-SSG structures generation according to dependencies across frequency, time, and quantization depth.
The first quantization layer is generated as an anchor through structured time-frequency prediction, while the remaining layers are generated in parallel at each corresponding time-frequency subset, conditioned on the anchor and available token context.
Together with sequential generation across frequency groups, this formulation explicitly accounts for three structural characteristics of music representations: the foundational role of the first quantization layer in structure formation, the dependence of higher-frequency details on lower-frequency structures, and the evolution of spectral structures across both frequency and time.
Furthermore, the dependency structure of 3D-SSG enables a one-step-offset interleaving of anchor and completion predictions.
Unlike simply executing the two passes sequentially, the proposed inference scheme exploits their conditional independence given the available token context, allowing anchor prediction of the current step and completion of the preceding step to be performed simultaneously.
Consequently, the generation of a complete quantization group requires only $F+T$ steps.
Thus, while the time-frequency anchor schedule is inspired by MusicGen's delay pattern, the complete three-dimensional dependency formulation, anchor-completion organization, and corresponding interleaved inference scheme are introduced in this work.
These contributions enable generative modeling to exploit the spectral organization of the learned representations while maintaining computational efficiency.

\section{Additional Implementation Details}

\subsection{MuseCodec Implementation}

For compression, we use the FMA-small subset from~\cite{fma2017}, containing 65.8 hours of audio across 8 balanced genres, together with an additional 42 hours sampled from FMA-medium, covering 4 additional genres. 
The internal Chinese dataset mainly consists of Mandarin pop music, with a smaller portion of Cantonese pop.

Table~\ref{tab:subband} summarizes the subband partition and downsampling configuration adopted by MuseCodec.
The frequency-bin ranges correspond to the one-sided STFT representation with 1025 frequency bins obtained from a 2048-point FFT at 44.1~kHz.
The corresponding frequency ranges therefore represent the approximate spectral regions covered by each subband.
Across three downsampling blocks, the frequency partition progressively shifts from a coarse separation to a finer allocation around low-frequency regions.
The first two blocks separate the spectrum at approximately 3.4~kHz and 11~kHz, reflecting the different perceptual roles of low-, mid-, and high-frequency components.
In the final block, the low-mid boundary is further moved to approximately 0.8~kHz, allocating additional representational capacity to bass and fundamental-frequency components that are important for music perception~\cite{audiofrequency2021}.

For the SAPS criterion, the weights
$(w_{\mathrm{en}},w_{\mathrm{hp}},w_{\nabla},w_{\mathrm{coh}})$
are set to
$[1.0,0.4,0.1,0.2]$,
$[0.95,0.65,0.45,0.2]$,
and
$[0.9,0.6,0.8,0.2]$
for the low-, mid-, and high-frequency subbands, respectively. The low-frequency subband uses the largest energy-preservation weight, while the high-frequency subband uses the largest local-variation weight. 
Also, SAPS requires 26 bits of sampling-phase side information for each encoded sequence, corresponding to approximately 0.0026~kbps of additional bitrate for 10-second sequences.

MuseCodec is trained using AdamW optimizer~\cite{adamw2017} with
$\beta_1=0.5$,
$\beta_2=0.9$,
an initial learning rate of $3\times10^{-4}$,
weight decay of $0.01$,
and an exponential learning-rate scheduler with decay factor $\gamma=0.995$.
Training is performed for 500k steps on NVIDIA RTX 3090 GPUs with a total batch size of 20. 
We use approximately 203 hours of data for training, 0.5 hours for validation, and 4 hours for evaluation.
For objective evaluation, FAD$_\infty$ uses music-pretrained LAION-CLAP embeddings~\cite{laionclap2023}. 
Following FreqCodec~\cite{funcodec2024} implementation, MuseCodec experiments use a random seed of 0. 

The final MuseCodec configuration was selected through iterative experiments focusing on reconstruction fidelity and spectrogram preservation.
The main explored factors include subband partitions, downsampling ratios, quantization layer allocation, and weights of SAPS criterion.
The final configuration was selected based on MS-STFT metric and qualitative spectrogram analysis on the validation set.
Unless otherwise specified, all quantitative results are obtained from a single training run using the reported configuration.

\begin{table}[t]
\centering
{
\small
\setlength{\tabcolsep}{1mm}
\begin{tabular}{c|c|c|c|>{\centering\arraybackslash}m{0.8cm}>{\centering\arraybackslash}m{0.8cm}}
    \toprule[0.03cm]
    \textbf{Block} &
    \textbf{Subband} &
    \makecell{\textbf{Bin}\\\textbf{Range}} &
    \makecell{\textbf{Frequency}\\\textbf{Range}\\(Hz)} &
    $\mathbf{F}\!\downarrow$ &
    $\mathbf{T}\!\downarrow$ \\
    \midrule[0.02cm]

    \multirow{3}{*}{1}
     & Low  & 0$\sim$158   & 0$\sim$3.4k   & 1 & 1 \\
     & Mid  & 159$\sim$512 & 3.4k$\sim$11k & 2 & 1 \\
     & High & 513$\sim$1024& 11k$\sim$22k  & 4 & 1 \\
    \midrule[0.02cm]

    \multirow{3}{*}{2}
     & Low  & 0$\sim$159   & 0$\sim$3.4k   & 2 & 2 \\
     & Mid  & 160$\sim$335 & 3.4k$\sim$11k & 4 & 2 \\
     & High & 336$\sim$463 & 11k$\sim$22k  & 8 & 2 \\
    \midrule[0.02cm]

    \multirow{3}{*}{3}
     & Low  & 0$\sim$19    & 0$\sim$0.8k   & 4 & 4 \\
     & Mid  & 20$\sim$123  & 0.8k$\sim$11k & 8 & 4 \\
     & High & 124$\sim$139 & 11k$\sim$22k  & 8 & 4 \\
    \bottomrule[0.03cm]
\end{tabular}
}
\caption{Subband partition and downsampling configuration across blocks. Bin ranges are defined on the input frequency grid of each block, while frequency ranges indicate the corresponding approximate spectral regions. $\mathbf{F}\!\downarrow$ and $\mathbf{T}\!\downarrow$ denote the frequency and temporal downsampling ratios.}
\label{tab:subband}
\end{table}

\subsection{MuseGen Implementation}

For music generation, we use JamendoMaxCaps~\cite{jamendomaxcaps2025}.
Each music recording is segmented into 30-second clips and paired with metadata, including musical attributes such as genre and tempo, together with a textual description generated by Qwen2~\cite{qwen22024}. We use about 15k hours for training and 10 hours for evaluation.
Since metadata annotations in this dataset are incomplete, they are treated as auxiliary information for data augmentation.
During training, selected metadata fields are incorporated into the description with a predefined probability of 0.25, improving conditioning diversity while remaining robust to missing annotations.

MuseGen adopts the \texttt{small} transformer configuration of MusicGen, with MuseCodec under its 15.46~kbps setting as the tokenizer.
The increased parameters mainly arise from projections required to interface with MuseCodec's spectral tokens.
Text conditioning is incorporated with a dropout rate of 0.15.
The model is trained for 250k steps on NVIDIA A100 GPUs using AdamW with D-Adaptation~\cite{dadam2023},
where
$\beta_1=0.9$,
$\beta_2=0.95$,
weight decay is set to 0.1,
and the total batch size is 86.
To improve training efficiency, 10-second crops are randomly sampled from each 30-second clip during training.
The final configuration was similarly selected through iterative experiments. 
MuseGen follows MusicGen and uses a random seed of 2036.

Following the distributional evaluation protocol adopted in VERSA~\cite{versa2025}, we compute distributional objective metrics in the LAION-CLAP Music embedding space~\cite{laionclap2023}. 
The calculation of FAD$_\infty$ follows~\cite{fadinf2024} to reduce finite-sample bias. KID is obtained following the Maximum-Mean-Discrepancy (MMD) formulation in~\cite{demystifying}. We compute an unbiased squared MMD using the cubic polynomial kernel:
\begin{equation}
    k(\mathbf{x},\mathbf{y})=(\mathbf{x}^{\top}\mathbf{y}+1)^3.
\end{equation}
We omit division by the feature dimension because the projected CLAP embeddings are already normalized in scale. 
Density and Coverage follow~\cite{naeem20a} with $k=5$, i.e., the radius of each reference embedding is defined as its Euclidean distance to its fifth-nearest reference neighbor.

\subsection{Selection and Configurations of Baselines}

\subsubsection{Compression Baselines}
For music compression, we compare MuseCodec with representative neural codecs covering different design philosophies.
EnCodec~\cite{encodec2022} represents the widely adopted neural audio codec framework.
DAC~\cite{dac2023} serves as a strong high-fidelity neural codec baseline.
HILCodec~\cite{hilcodec2024} represents a lightweight neural codec designed for high-fidelity reconstruction with spectral guidance.
FreqCodec~\cite{funcodec2024} serves as a strong spectral-domain neural codec baseline. 
Pupu-Codec~\cite{pupucodec2025} represents a recent codec design incorporating aliasing-aware neural audio synthesis.
BSCodec~\cite{wang2026bscodec} serves as a highly relevant multi-band neural codec baseline with band-wise codec design.
Opus~\cite{opus2012} is included as a traditional perceptual audio codec.
To ensure fair bitrate comparison on the same 44.1~kHz datasets, we modify the downsampling ratios and the numbers of quantization layers while preserving the remaining configurations of the original implementations.
Specifically, EnCodec and HILCodec use downsampling ratios of $[2,4,5,6]$, DAC uses $[2,4,4,8]$, and Pupu-Codec uses $[2,2,2,4,8]$.
For these baselines, 9 and 5 quantization layers are used for the higher- and lower-bitrate settings, respectively.
Since FreqCodec operates in the spectral domain, we set the downsampling ratios to $[[8,1],[4,1],[4,1],[4,1]]$, where frequency resolution is progressively reduced to match the required one-dimensional latent representation before its LSTM module. To compensate for the aggressive frequency reduction, temporal downsampling is removed.
18 and 10 quantization layers are used for the higher- and lower-bitrate settings, respectively.
For BSCodec, we adopt its 3-band configuration and adapt the frequency partition to 44.1~kHz audio, resulting in frequency bands of $[0,4]$, $[4,8]$, and $[8,22]$~kHz.
The downsampling ratios are set to $[2,4,4,8]$. 
For the lower-bitrate setting, we use its SimVQ variant with a $2^{17}$-entry codebook and one codebook per frequency band.
For the higher-bitrate setting, we use its RVQ variant with codebook size of 1024 and three quantization layers per band.
All retrained neural codec baselines use the same training corpus as MuseCodec and undergo at least 500k training steps with total batch sizes of at least 20.
Except for the adaptations required to match the sampling rate and target bitrates, the remaining training configurations follow their respective original implementations.
Since Opus operates at 48~kHz, evaluation audio is resampled accordingly.
We report results at 16 and 32~kbps. 

It is worth noting that BSCodec was originally developed for 24~kHz audio and its architecture and frequency-band configurations were optimized under that sampling condition.
Although we adapt its multi-band design to 44.1~kHz music by adjusting the frequency partition, such adaptation may introduce additional challenges, particularly for frequency regions beyond its original operating range.
This can affect certain objective metrics under the current evaluation setting.
Nevertheless, as shown in Fig.\ref{fig:reconerror} in the main paper, BSCodec still achieves competitive reconstruction fidelity in the mid- and high-frequency regions, demonstrating the effectiveness of its multi-band representation design.

In addition to the retrained compression baselines, we include SpectroStream~\cite{spectrostream} as a recent spectral-domain neural codec baseline.
Since its complete training implementation is not publicly available, we evaluate SpectroStream using its officially released pretrained models at approximately matched bitrates of 16 and 8.75~kbps.
The models are evaluated on the same music evaluation datasets using the same objective evaluation protocol.

\subsubsection{Generation Baselines}
The goal of MuseGen is to develop an innovative way of generative modeling on the proposed spectrally structured music representations, improving the spectral expressiveness of generation, rather than to establish a standalone music generation system independent of representation learning. Therefore, we focus on MusicGen~\cite{musicgen2023} as the primary generation baseline, as it is a representative codec-token-based generation work that models discrete audio tokens produced by a waveform-domain codec and remains a strong and widely adopted baseline for high-quality music generation~\cite{versa2025}. This setting provides a meaningful comparison between conventional temporally organized codec representations and the proposed time-frequency structured representations.
We additionally include MAGNeT~\cite{magnet2024} as a representative non-autoregressive codec-token-based generation baseline.
Unlike MusicGen, which generates tokens autoregressively following a delay pattern, MAGNeT employs iterative masked token prediction, providing a complementary reference for examining the trade-off between generation quality and computational efficiency.
We evaluate MAGNeT under different inference-step configurations to examine this trade-off.
Comparisons with other recent music generation systems are challenging due to substantial differences in latent representations, training corpora, conditioning mechanisms, and evaluation protocols. Therefore, we use MusicGen as a representative reference, MAGNeT as a supplementary baseline, and further analyze MuseGen through objective metrics, subjective evaluations, temporal dynamics analysis, and ablation studies to demonstrate the effectiveness of the proposed generative modeling scheme.

\subsection{Subjective Evaluation Protocols}

\subsubsection{Music Compression}

For each evaluation dataset, five randomly selected 10-second samples are used, resulting in ten evaluation samples in total.
The original recording serves as the reference, while a version low-pass filtered with a cutoff frequency of 3.5~kHz is used as the anchor.
Ten expert listeners participate in the MUSHRA evaluation~\cite{mushra2018}, rating each reconstructed sample on a continuous scale according to the standard MUSHRA protocol.

\subsubsection{Music Generation}

For music generation, ten samples are randomly selected from the evaluation set.
For each sample, listeners are provided with the full audio prompt, the corresponding textual prompt, and the generated continuation.
Ten expert listeners independently evaluate each continuation on a continuous scale from 0 to 100 according to three criteria:
(i) perceived audio quality, reflecting naturalness, clarity, and perceptual artifacts;
(ii) audio-prompt relevance, measuring consistency with the prompt in terms of rhythm, melody, timbre, instrumentation, and musical style; and
(iii) text-prompt relevance, evaluating semantic consistency with the textual description.
This protocol jointly assesses perceptual quality together with continuation consistency. 

\section{Additional Experimental Results}

\subsection{Additional Analysis of MuseCodec}

To further understand the behavior of MuseCodec, we provide additional analyses from both reconstruction and representation perspectives, together with a complementary comparison with a recent spectral-domain neural codec and an investigation of the influence of the internal training dataset.

\begin{figure}[t]
    \centering
    \includegraphics[width=0.9\columnwidth]{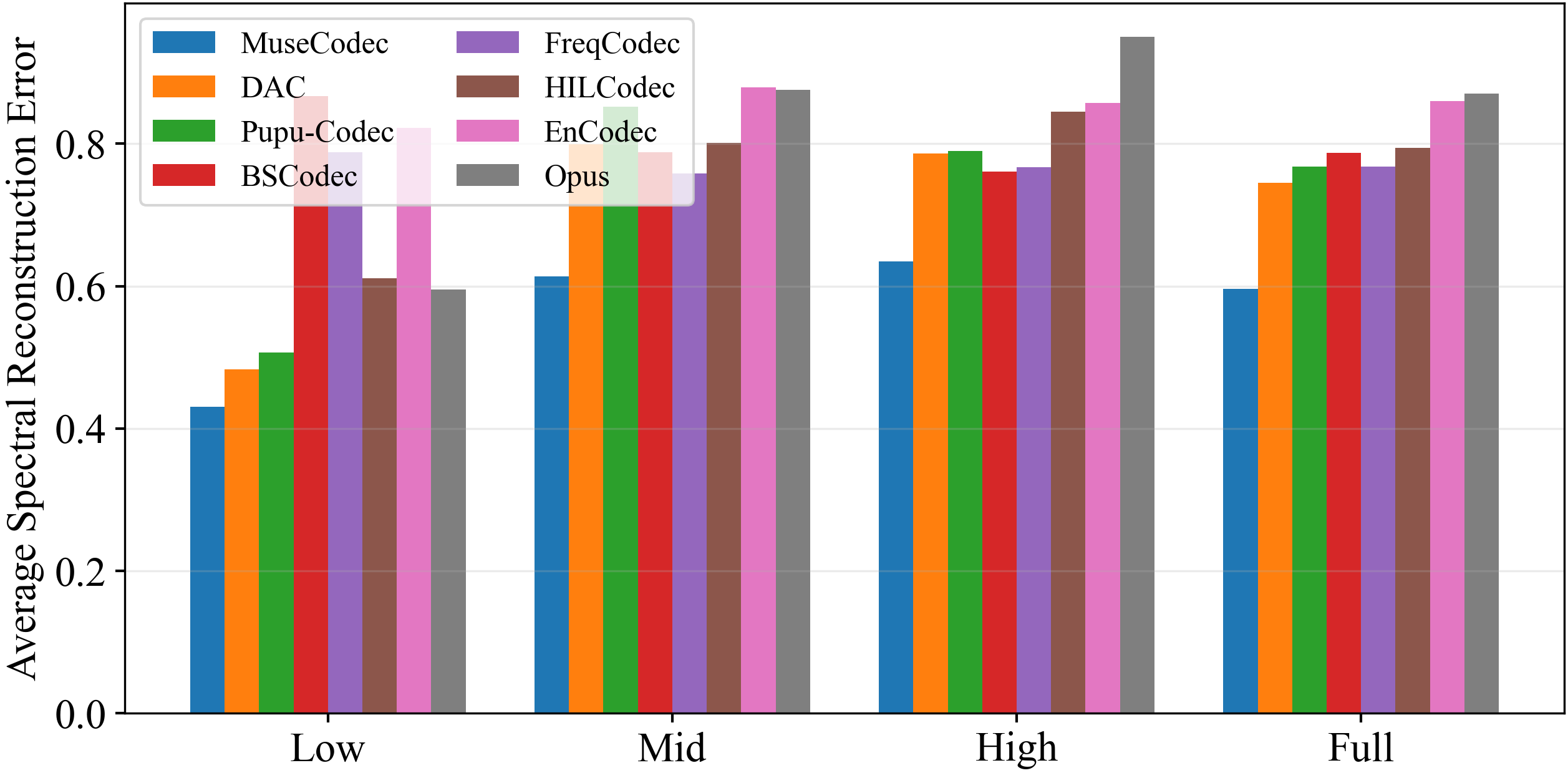}
    \caption{Subband-wise reconstruction error at the 16~kbps setting. Opus is analyzed under 32~kbps. Errors are summarized over low-, mid-, high-, and full-band regions. MuseCodec obtains the lowest error in all regions. }
    \label{fig:subband_error_bar}
\end{figure}

\begin{figure}[t]
    \centering
    \includegraphics[width=0.9\columnwidth]{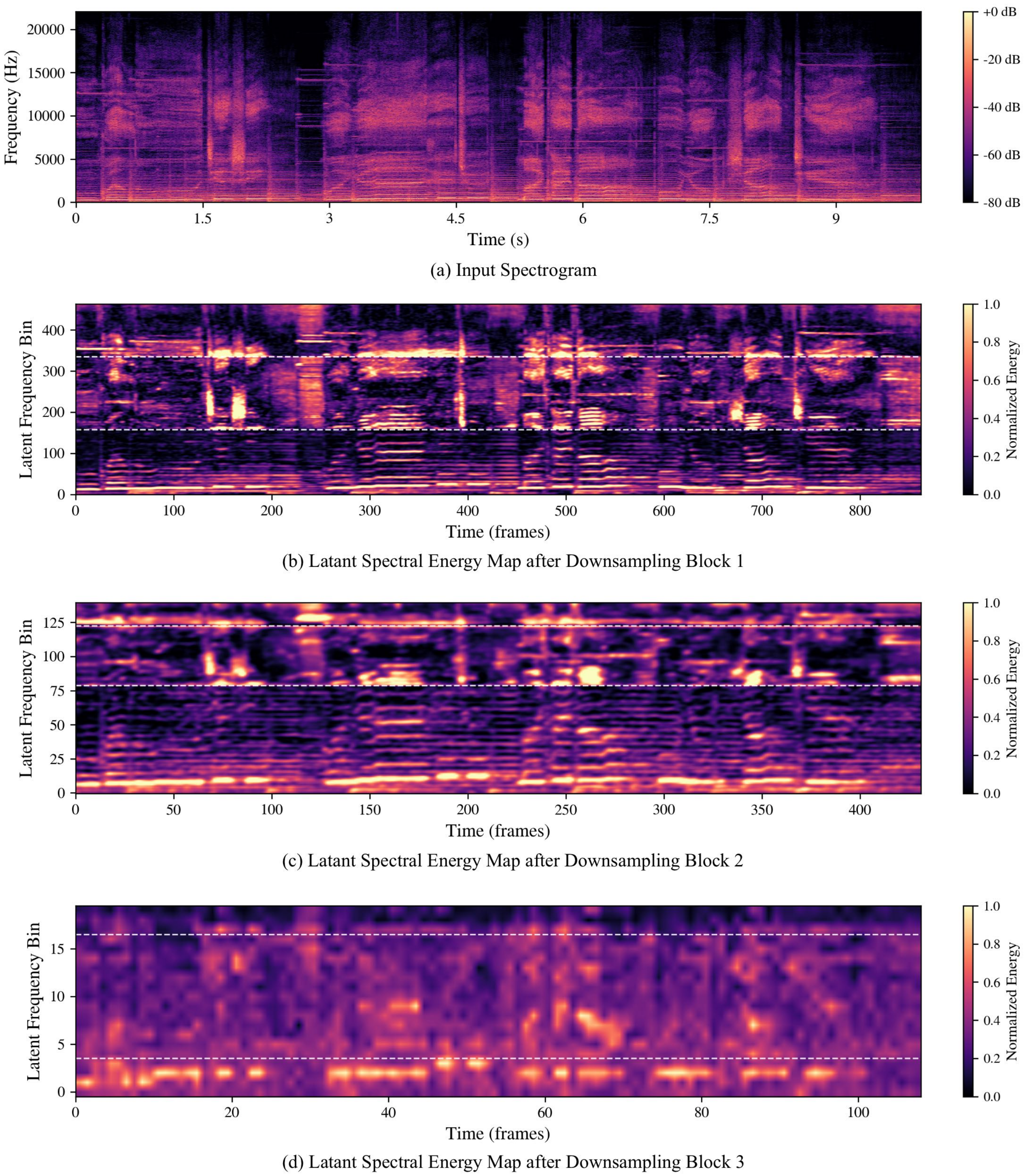}
    \caption{Latent spectral energy visualization across MuseCodec downsampling stages. The representation becomes progressively more compact while retaining salient time-frequency structures. }
    \label{fig:latent_spectral_stages}
\end{figure}

\subsubsection{Subband-Wise Reconstruction Analysis}

Fig.\ref{fig:subband_error_bar} summarizes the reconstruction error over different frequency regions at the 16~kbps setting.
Unlike the frequency-wise error curve presented in Fig.\ref{fig:reconerror} of the main paper, this figure aggregates errors into low-, mid-, high-, and full-band regions, providing a more compact comparison across models.
MuseCodec consistently achieves the lowest reconstruction error in every frequency region, indicating that the proposed representation improves fidelity across the full frequency range. 
This observation further supports the effectiveness of the frequency-dependent and structure-preserving spectrogram sampling.

\subsubsection{Latent Spectral Representation Analysis}

Fig.\ref{fig:latent_spectral_stages} further visualizes the latent spectral energy throughout the encoder.
As downsampling proceeds, the representation becomes progressively more compact while preserving the dominant harmonic structures and localized spectral details.
Meanwhile, the remaining latent resolution gradually concentrates around perceptually important regions, especially low- and mid-frequency components.
These visualizations suggest that MuseCodec not only compresses the representation but also progressively organizes spectrogram information into a compact yet structured latent space suitable for both reconstruction and subsequent generative modeling.

\subsubsection{Additional Comparison with SpectroStream}

We additionally compare MuseCodec with SpectroStream~\cite{spectrostream}, a recent spectral-domain neural codec.
Comparing Table~\ref{tab:spectrostream} with the results reported in the main paper, MuseCodec consistently achieves lower FAD$_\infty$, MS-STFT, MS-Mel, and LSD, together with higher ViSQOL, across both bitrate settings and evaluation
datasets.
These results further support the effectiveness of the proposed frequency-dependent and structure-preserving spectrogram modeling.

\begin{table}[t]
    \centering
    {
    \small
    \setlength{\tabcolsep}{1mm}
    \resizebox{\columnwidth}{!}{%
    \begin{tabular}{c|c|ccccc}
        \toprule
        \textbf{Dataset} &
        \makecell{\textbf{Bitrate}\\(kbps)} &
        \makecell{\textbf{FAD}$_\infty$\\($\downarrow$)} &
        \makecell{\textbf{MS-STFT}\\($\downarrow$)} &
        \makecell{\textbf{MS-Mel}\\($\downarrow$)} &
        \makecell{\textbf{LSD}\\($\downarrow$)} &
        \makecell{\textbf{ViSQOL}\\($\uparrow$)} \\
        \midrule
        \multirow{2}{*}{iCH}
        & 16   & 0.042 & 1.326 & 0.388 & 7.116 & 4.511 \\
        & 8.75 & 0.049 & 1.374 & 0.423 & 7.256 & 4.433 \\
        \midrule
        \multirow{2}{*}{FMA}
        & 16   & 0.047 & 1.289 & 0.406 & 6.678 & 4.382 \\
        & 8.75 & 0.060 & 1.340 & 0.441 & 6.795 & 4.267 \\
        \bottomrule
    \end{tabular}%
    }
    }
    \caption{Additional compression results of SpectroStream
    using officially released pretrained weights.}
    \label{tab:spectrostream}
\end{table}

\subsubsection{Impact of the Internal Training Dataset}

Although all retrained neural codec baselines use the same training corpus as MuseCodec, the inclusion of the non-public internal Chinese (iCH) dataset may raise concerns regarding the fairness and reproducibility of the comparative results.
To examine the influence of this additional training data, we retrain MuseCodec exclusively on the publicly available FMA dataset while retaining the same model architecture, bitrate, and training configuration.

\begin{table}[t]
    \centering
    {
    \small
    \setlength{\tabcolsep}{1mm}
    \begin{tabular}{c|ccccc}
        \toprule
        \makecell{\textbf{Training}\\\textbf{Data}} &
        \makecell{\textbf{FAD}$_\infty$\\($\downarrow$)} &
        \makecell{\textbf{MS-STFT}\\($\downarrow$)} &
        \makecell{\textbf{MS-Mel}\\($\downarrow$)} &
        \makecell{\textbf{LSD}\\($\downarrow$)} &
        \makecell{\textbf{ViSQOL}\\($\uparrow$)} \\
        \midrule
        FMA+iCH
        & 0.037 & 0.905 & 0.324
        & 5.747 & 4.488 \\
        FMA only
        & 0.038 & 0.899 & 0.316
        & 5.744 & 4.482 \\
        \bottomrule
    \end{tabular}%
    }
    \caption{Reconstruction performance of MuseCodec with and without the internal training dataset. Both configurations are evaluated on FMA at 15.46~kbps.}
    \label{tab:training_data}
\end{table}

As shown in Table~\ref{tab:training_data}, MuseCodec trained exclusively on FMA achieves reconstruction performance closely matching that of the model trained on the combined corpus across all five objective metrics.
These results indicate that the competitive reconstruction performance of MuseCodec on FMA is not critically dependent on the inclusion of the internal dataset, further supporting the fairness of our comparative evaluation and the reproducibility of the proposed approach using publicly available training data.

\subsection{Additional Analysis of MuseGen}

We further detail the generation dynamics consistency analyses summarized in the main paper and provide an additional comparison with a representative non-autoregressive music generation baseline.
Unlike perceptual metrics that primarily evaluate audio quality or realism, these analyses examine whether a generated continuation preserves the temporal energy evolution and broad spectral characteristics of its paired reference recording.
They therefore provide complementary perspectives on how well the generated music follows the dynamic and time-frequency structure implied by the conditioning audio prompt.

For each evaluation sample, we consider three signals:
(i) the reference recording, consisting of the conditioning prompt followed by the original continuation;
(ii) the MuseGen output generated from the same prompt; and
(iii) the MusicGen output generated from the same prompt.
Only the continuation region is included when computing the reported consistency metrics, while the shared prompt region is used for alignment and normalization.

\subsubsection{Temporal Envelope Consistency}

For each sample, we first extract a short-time root-mean-square (RMS) energy envelope:
\begin{equation}
    e_t =
    \sqrt{
    \frac{1}{N}
    \sum_{n=1}^{N}
    x_t^2(n)
    },
\end{equation}
where $x_t(n)$ denotes the $n$-th waveform sample within the $t$-th analysis frame and $N$ is the frame length.
The resulting RMS envelope is converted to the decibel scale and smoothed using a moving-average filter to suppress short-term fluctuations while retaining longer-term dynamic evolution.
Before evaluating the continuation, each generated envelope is normalized using the shared prompt region.

We evaluate temporal dynamics consistency using envelope correlation, normalized mean absolute error (NMAE), and boundary energy discontinuity.
The temporal envelope correlation is calculated as the Pearson correlation between temporal envelopes of the reference and generated continuation. 
A larger value indicates better preservation of the reference temporal evolution.
NMAE is calculated as:
\begin{equation}
    \operatorname{NMAE}
    =
    \frac{
    \frac{1}{T}
    \sum_{t=1}^{T}
    \left|
    e^{\mathrm{ref}}_t
    -
    e^{\,\mathrm{gen}}_t
    \right|
    }{
    P_{95}\!\left(e^{\mathrm{ref}}\right)
    -
    P_{5}\!\left(e^{\mathrm{ref}}\right)
    +
    \epsilon
    },
\end{equation}
where $P_{5}$ and $P_{95}$ denote the 5th and 95th percentiles of the reference envelope, respectively.
A smaller value indicates closer agreement in temporal envelope magnitude.
Boundary energy discontinuity is calculated as the energy change between the final prompt frame and the first generated frame.
A smaller value indicates smoother energy transition.

The paired results are visualized using connected scatter plots, where each line corresponds to one evaluation sample.
Mean values and 95\% confidence intervals summarize the overall tendency, and statistical significance is evaluated using paired Wilcoxon signed-rank tests.
As shown in Fig.\ref{fig:gendynamics} of the main paper, MuseGen achieves significantly higher temporal envelope correlation than MusicGen ($p<0.05$).
MuseGen also shows improved NMAE and competitive boundary continuity, indicating more consistent preservation of prompt-conditioned temporal dynamics. 

\begin{figure}[!t]
    \centering
    \includegraphics[width=0.94\columnwidth]{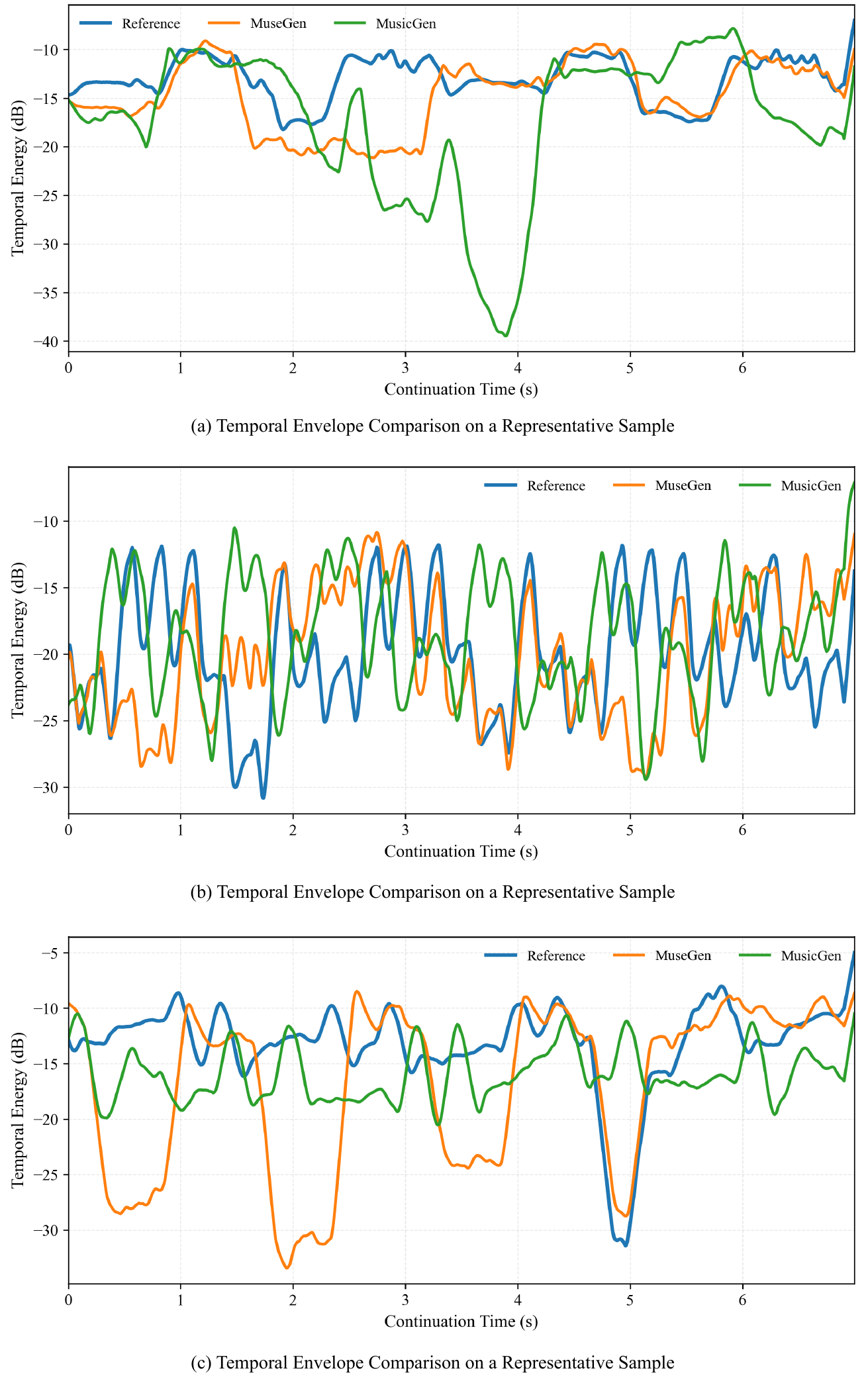}
    \caption{
    Representative temporal envelope comparisons.
    Each subplot compares the reference continuation with the continuations generated by MuseGen and MusicGen under the same conditioning prompt.
    }
    \label{fig:temporal_examples}
\end{figure}

To better understand the temporal dynamics consistency results, Fig.\ref{fig:temporal_examples} visualizes representative temporal envelopes from three evaluation samples.
These examples illustrate several generation behaviors observed during evaluation.
In Fig.\ref{fig:temporal_examples}(a), MuseGen closely follows the reference energy evolution, whereas MusicGen exhibits a noticeably different temporal trajectory.
Figure\ref{fig:temporal_examples}(b) shows a case in which both systems generate continuations that are well aligned with the reference.
Figure\ref{fig:temporal_examples}(c) presents a more challenging example.
Although MuseGen exhibits slightly larger local fluctuations than MusicGen, it captures a prominent dynamic characteristic of the reference that MusicGen fails to reproduce.
These examples suggest that MuseGen more consistently preserves the overall temporal progression implied by the prompt while still allowing diverse continuation behavior.

\subsubsection{Spectral Envelope Consistency}

We additionally evaluate whether the generated continuations preserve the broad spectral characteristics of their paired references.
For each signal, we compute a mel-scaled power spectrogram:
\begin{equation}
    M_{m,t}
    =
    \sum_f
    H_m(f)
    \left|
    X_{f,t}
    \right|^2,
\end{equation}
where $X_{f,t}$ denotes the STFT coefficient at frequency bin $f$ and frame $t$, and $H_m(f)$ is the response of the $m$-th mel filter.
The mel spectrogram is converted to the logarithmic scale and lightly smoothed along the mel-frequency axis to suppress local fluctuations while retaining the broad spectral envelope.
As in the temporal analysis, the shared prompt is used to normalize the spectral envelopes of the two models.
We denote the resulting processed log-mel spectral envelope by $S_{m,t}$.

We report three metrics: spectral profile correlation, spectral profile MAE, and framewise spectral correlation.
First, the time-averaged spectral profile is computed as:
\begin{equation}
    \overline{S}_m
    =
    \frac{1}{T}
    \sum_{t=1}^{T}
    S_{m,t}.
\end{equation}
Spectral profile correlation measures the similarity between the reference and generated time-averaged spectral envelopes through Pearson correlation. 
A larger value indicates that the generated continuation better reproduces the overall spectral shape of the reference.
Spectral profile MAE measures their absolute difference:
\begin{equation}
    E_{\mathrm{profile}}
    =
    \frac{1}{M}
    \sum_{m=1}^{M}
    \left|
    \overline{S}^{\mathrm{ref}}_m
    -
    \overline{S}^{\,\mathrm{gen}}_m
    \right|.
\end{equation}
A smaller value indicates closer agreement in spectral energy distribution.
Finally, framewise spectral correlation evaluates the similarity of the spectral envelopes at each temporal frame:
\begin{equation}
    \rho_{\mathrm{frame}}
    =
    \frac{1}{T}
    \sum_{t=1}^{T}
    \operatorname{corr}
    \left(
    S^{\mathrm{ref}}_{:,t},
    S^{\,\mathrm{gen}}_{:,t}
    \right).
\end{equation}
A larger value indicates that the generated continuation more consistently follows the evolving spectral shape of its paired reference.

\begin{table}[!t]
\centering
{
\small
\setlength{\tabcolsep}{1mm}
\begin{tabular}{c|ccc}
\toprule
\textbf{Model}
&
\makecell{\textbf{Profile Corr.} \\ ($\uparrow$)}
&
\makecell{\textbf{Profile MAE} \\ ($\downarrow$)}
&
\makecell{\textbf{Framewise Corr.} \\ ($\uparrow$)}
\\
\midrule
MusicGen & 0.9678          & 4.4452          & 0.9138          \\
MuseGen  & \textbf{0.9887} & \textbf{3.0165} & \textbf{0.9399} \\
\bottomrule
\end{tabular}
}
\caption{
Spectral envelope consistency between generated continuations and their paired references.
Profile correlation and MAE evaluate time-averaged spectral envelope, whereas framewise correlation evaluates its temporal evolution.
}
\label{tab:spectral_envelope}
\end{table}

As shown in Table~\ref{tab:spectral_envelope}, both MuseGen and MusicGen achieve high spectral envelope consistency. 
MuseGen nevertheless performs better across all three metrics.
In particular, it achieves a higher spectral profile correlation and lower profile MAE, suggesting closer agreement in both the relative spectral shape and absolute energy distribution.
Its higher framewise correlation further indicates that this advantage is maintained as the spectral envelope evolves over time.

\begin{figure}[!t]
    \centering
    \includegraphics[width=0.94\columnwidth]{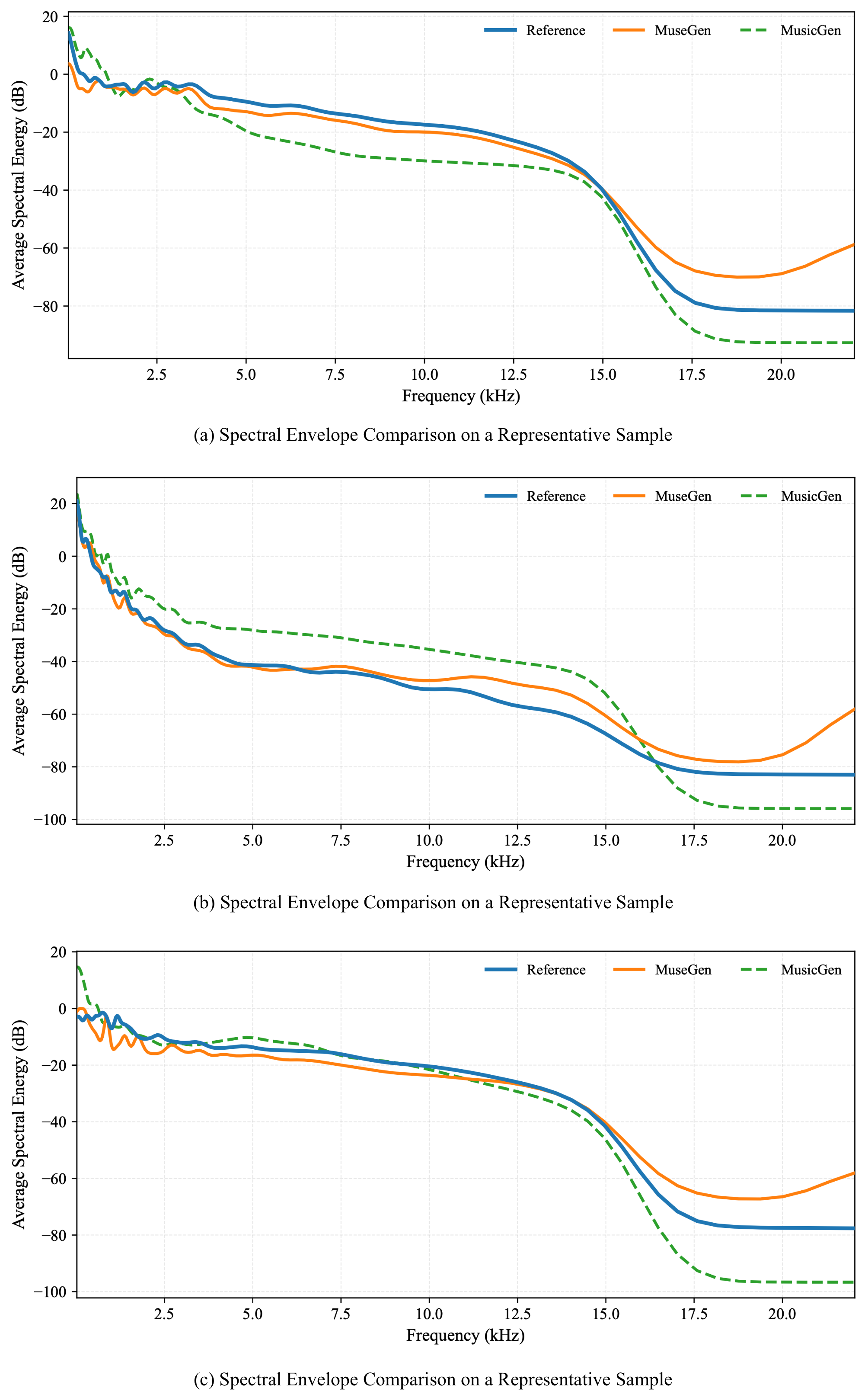}
    \caption{
    Representative spectral envelope comparisons.
    Each subplot shows the time-averaged log-mel spectral envelopes of the reference continuation and the corresponding continuations generated by MuseGen and MusicGen.
    }
    \label{fig:spectral_examples}
\end{figure}

Fig.\ref{fig:spectral_examples} presents the spectral-envelope comparisons on the same three examples in Fig.\ref{fig:temporal_examples}.
In all three examples, both models broadly follow the reference profile, consistent with their high correlations in Table~\ref{tab:spectral_envelope}.
However, the MuseGen curves more closely align with the reference, while MusicGen exhibits relatively larger deviations.
Taken together with the temporal analysis, the results suggest that MuseGen preserves both the temporal dynamics and spectral organization implied by the audio prompt.

\begin{table}[t]
    \centering
    {
    \small
    \setlength{\tabcolsep}{2mm}
    \begin{tabular}{l|cc}
        \toprule
        \textbf{Metric} &
        \textbf{MusicGen} &
        \textbf{MuseGen} \\
        \midrule
        FLOPs (G) ($\downarrow$)
        & 4868 & 7642 \\
        Peak GPU memory (GiB) ($\downarrow$)
        & 4.594 & 5.702 \\
        LM latency (s) ($\downarrow$)
        & 13.836 & 10.750 \\
        Prediction-only RTF ($\downarrow$)
        & 1.383 & 1.075 \\
        Throughput (audio s/s) ($\uparrow$)
        & 0.719 & 0.848 \\
        \bottomrule
    \end{tabular}
    }
    \caption{Additional computational efficiency measurements
    of MusicGen and MuseGen.
    Prediction-only RTF excludes codec decoding, while throughput
    measures end-to-end generation efficiency.}
    \label{tab:generation_efficiency}
\end{table}

\subsubsection{Computational Efficiency}

We provide additional measurements of floating-point operations (FLOPs), peak GPU memory, language model (LM) prediction latency, prediction-only RTF, and end-to-end generation throughput.
Prediction-only RTF excludes codec decoding and measures the time required for token prediction relative to the duration of the generated audio.
As shown in Table~\ref{tab:generation_efficiency}, MuseGen requires more FLOPs and higher peak GPU memory than MusicGen.
This reflects the increased computational workload associated with modeling spectrally structured tokens, including their larger number of token streams and the processing of three-dimensional dependencies.
Nevertheless, MuseGen achieves lower LM prediction latency and prediction-only RTF, reducing the token prediction time by approximately 22.3\% compared with MusicGen.
This demonstrates that the inference advantage of MuseGen extends to the token prediction stage rather than arising solely from codec decoding.
Furthermore, MuseGen achieves approximately 17.9\% higher end-to-end generation throughput.
These results highlight the distinction between computational workload and practical inference efficiency.
Although 3D-SSG introduces additional computation and memory requirements, its structured dependency formulation and interleaved prediction scheme reduce sequential execution and expose greater parallelism during inference.
Consequently, MuseGen achieves lower practical generation latency despite its higher computational workload.

\begin{table}[t]
    \centering
    {
    \small
    \setlength{\tabcolsep}{1.2mm}
    \begin{tabular}{c|ccccc}
        \toprule
        \textbf{Steps} &
        \makecell{\textbf{RTF}\\($\downarrow$)} &
        \makecell{\textbf{FAD}$_\infty$\\($\downarrow$)} &
        \makecell{\textbf{KID}\\($\downarrow$)} &
        \makecell{\textbf{Density}\\($\uparrow$)} &
        \makecell{\textbf{Coverage}\\($\uparrow$)} \\
        \midrule
        180 & 0.903 & 0.486 & 1.921 & 0.102 & 0.107 \\
        456 & 1.561 & 0.485 & 1.912 & 0.104 & 0.112 \\
        \bottomrule
    \end{tabular}
    }
    \caption{Additional generation results of MAGNeT
    under different inference-step configurations.}
    \label{tab:magnet}
\end{table}

\subsubsection{Additional Comparison with MAGNeT}

We additionally compare MuseGen with MAGNeT~\cite{magnet2024}, a representative non-autoregressive codec-token-based generation model.
We evaluate MAGNeT with 180 and 456 generation steps, where the latter matches the number of generation steps required by MuseGen.
Both configurations use the same model with 420.37M parameters.
As shown in Table~\ref{tab:magnet}, compared with the MuseGen results reported in the main paper, MAGNeT's distributional generation quality is lower across all four objective metrics.
These results suggest that the effectiveness of 3D-SSG arises not simply from reducing the number of generation steps, but also from explicitly organizing prediction according to the multidimensional dependencies of the learned music representations, providing a favorable balance between distributional generation quality and practical inference efficiency.

\begin{table}[t]
    \centering
    {
    \small
    \setlength{\tabcolsep}{1mm}
    \resizebox{\columnwidth}{!}{%
    \begin{tabular}{c|c|ccccc}
        \toprule
        \textbf{Variant} &
        \makecell{\textbf{Params}\\(M)} &
        \makecell{\textbf{FAD}$_\infty$\\($\downarrow$)} &
        \makecell{\textbf{MS-STFT}\\($\downarrow$)} &
        \makecell{\textbf{MS-Mel}\\($\downarrow$)} &
        \makecell{\textbf{LSD}\\($\downarrow$)} &
        \makecell{\textbf{ViSQOL}\\($\uparrow$)} \\
        \midrule
        Non-DBSS
        & 65.06 & 0.117 & 0.905 & 0.322 & 6.824 & 4.522 \\
        DBSS
        & 65.70 & \textbf{0.092} & \textbf{0.877}
        & \textbf{0.309} & \textbf{6.606} & \textbf{4.563} \\
        \bottomrule
    \end{tabular}%
    }
    }
    \caption{Capacity-matched ablation of DBSS on iCH at 15.46~kbps. Both variants retain SAPS.}
    \label{tab:ablation_dbss_capacity}
\end{table}

\begin{table}[t]
    \centering
    {
    \small
    \setlength{\tabcolsep}{1.5mm}
    \begin{tabular}{c|ccc}
        \toprule
        \textbf{Variant} &
        \makecell{\textbf{Params}\\(M)} &
        \makecell{\textbf{Encoder}\\(ms)} &
        \makecell{\textbf{Decoder}\\(ms)} \\
        \midrule
        SAPS-only & 44.90 & 83.18  & 30.47 \\
        Non-DBSS  & 65.06 & 102.60 & 69.76 \\
        DBSS+SAPS & 65.70 & 140.23 & 80.26 \\
        \bottomrule
    \end{tabular}
    }
    \caption{Parameter counts and inference latencies of MuseCodec ablation variants. Non-DBSS denotes the capacity-matched variant without DBSS.}
    \label{tab:ablation_dbss_latency}
\end{table}

\begin{figure*}[t]
    \centering
    \includegraphics[width=1.0\textwidth]{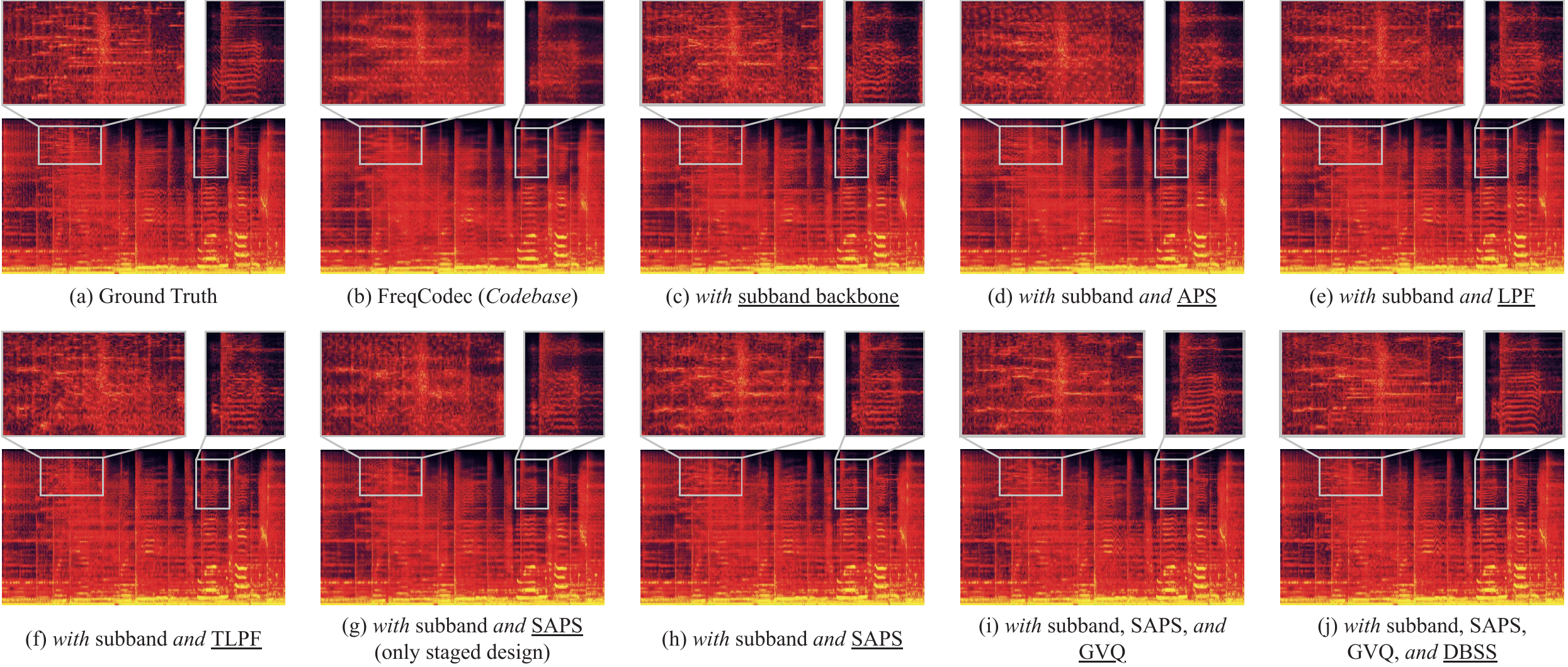}
    \caption{
    Spectrogram visualization of progressive MuseCodec ablations.
    The highlighted regions correspond to those in Fig.\ref{fig:spectrorecon} of the main paper.
    Underlined module names denote the component introduced at each ablation stage.
    }
    \label{fig:ablation}
\end{figure*}

\begin{table*}[t]
\centering
{
\small
\setlength{\tabcolsep}{1mm}
\begin{tabular}{c|ccc|cccc}
\toprule
\textbf{Model} & \textbf{\makecell{Params\\(M)}} & \textbf{RTF} & \textbf{\makecell{Generation\\Steps}} & \textbf{FAD$_\infty$ ($\downarrow$)} & \textbf{KID ($\downarrow$)} & \textbf{Density ($\uparrow$)} & \textbf{Coverage ($\uparrow$)} \\
\midrule
MuseGen (\textit{separated}) & 522.14 & 1.558 & 904 & 0.192 & 0.705 & 0.597 & 0.693 \\
MuseGen (\textit{interleaved}) & 522.14 & 1.179 & 456 & 0.200 & 0.675 & 0.619 & 0.693 \\
\bottomrule
\end{tabular}
}
\caption{
Ablation study of MuseGen inference.
Separated inference generates anchor and completion passes independently, whereas interleaved inference executes the two passes jointly using the proposed 3D-SSG schedule.
}
\label{tab:ablation_gen}
\end{table*}

\section{Additional Ablation Studies}

\subsection{Additional Ablation Analysis of MuseCodec}

\subsubsection{Spectrogram Reconstruction Analysis}

In the main paper, we conduct ablation experiments incrementally on the internal Chinese (iCH) dataset at 15.46~kbps using the same training configuration for 150k steps, following the design progression of MuseCodec. 
To further understand the contribution of each proposed component, Fig.\ref{fig:ablation} visualizes spectrogram reconstructions of different ablation variants on the same challenging music excerpt.
The highlighted regions are identical to those in Fig.\ref{fig:spectrorecon} of the main paper, allowing direct comparison of transient preservation and harmonic reconstruction.
Starting from the FreqCodec codebase in Fig.\ref{fig:ablation}(b), both the high-frequency transient event and harmonic structure appear noticeably blurred.
Introducing the subband backbone in Fig.\ref{fig:ablation}(c) substantially improves the reconstruction of both regions, demonstrating the benefit of allocating representation capacity according to the frequency characteristics of music.
Fig.\ref{fig:ablation}(d)-(f) compare representative sampling strategies under the same subband backbone.
Directly applying APS~\cite{chaman2021truly} produces less stable reconstructions under large downsampling ratios, with blurred transients and harmonic structures. This may result from applying a single phase-selection formulation across time and frequency despite their different structural characteristics in music spectrograms.
LPF~\cite{zhang2019making} improves harmonic reconstruction by explicitly controlling aliasing but noticeably suppresses high-frequency transient details.
TLPF~\cite{tlpf2021} partially alleviates this issue, yet the low-pass filtering process still removes useful fine-grained spectrogram information.
Fig.\ref{fig:ablation}(g)-(i) illustrate the progressive improvements introduced by SAPS and GVQ~\cite{hificodec2023}.
The staged design of SAPS already reduces the instability observed in APS, while the complete SAPS further improves both reconstruction stability and local structural preservation.
Although SAPS improves adaptive sampling, high-frequency transients remain slightly blurred because aliasing is still handled only implicitly.
Adding GVQ further enhances reconstruction quality by better matching quantization capacity to the learned subband representation.
Finally, Fig.\ref{fig:ablation}(j) shows the complete MuseCodec.
By explicitly separating contour-preserving and detail-preserving pathways, DBSS substantially improves the reconstruction of both highlighted regions, producing cleaner transient structures, sharper harmonics, and fewer reconstruction artifacts.

\subsubsection{Capacity-Matched Ablation of DBSS}

While SAPS introduces no additional learnable parameters, DBSS increases the model capacity from 44.90M to 65.70M parameters due to its complementary contour-preserving and detail-preserving pathways.
To further distinguish the contribution of the proposed dual-branch design from that of increased model capacity, we introduce an additional non-DBSS variant that retains SAPS but expands the conventional sampling architecture to 65.06M parameters, closely matching the capacity of the complete MuseCodec.
The additional variant follows the same training and evaluation protocol as the ablation experiments reported in the main paper. 
As shown in Table~\ref{tab:ablation_dbss_capacity}, despite their closely matched parameter counts, the complete MuseCodec consistently outperforms the non-DBSS variant across all five objective metrics. These results suggest that the reconstruction improvements introduced by DBSS cannot be attributed solely to increased model capacity, but also arise from its explicit separation of contour and detail modeling during spectrogram sampling and reconstruction.
We further examine the computational overhead introduced by DBSS in Table~\ref{tab:ablation_dbss_latency}. Compared with the SAPS-only variant, the complete MuseCodec introduces additional parameters and increases both encoder and decoder latency. Although the capacity-matched non-DBSS variant achieves lower inference latency than the complete MuseCodec, its reconstruction performance remains consistently inferior across all evaluated metrics. These results characterize the trade-off between reconstruction fidelity and computational efficiency introduced by the proposed dual-branch design, highlighting the effectiveness of DBSS for high-fidelity music representation learning.

\subsection{Additional Ablation Analysis of MuseGen}

A key design of 3D Structured Semi-Autoregressive Generation is the interleaving of the anchor and completion passes during inference.
Table~\ref{tab:ablation_gen} compares the original separated inference with the proposed interleaved inference under identical training and evaluation settings.
The two inference strategies achieve comparable distributional quality.
Interleaved inference even produces slightly better KID and Density while maintaining the same Coverage and comparable FAD$_\infty$, indicating that the proposed inference schedule introduces no noticeable degradation in generation quality.
Meanwhile, the number of generation steps is reduced from 904 to 456, leading to a corresponding reduction in real-time factor from 1.558 to 1.179.
These results validate the dependency design of 3D-SSG, where the completion pass depends only on anchor tokens generated at the same time-frequency location.
Consequently, the two passes can be safely interleaved during inference without changing the underlying prediction dependencies, substantially improving generation efficiency.

\subsection{Generation Inference Complexity}

Real-time factor (RTF) is measured under identical inference settings for MusicGen~\cite{musicgen2023}, MuseGen (separated), and MuseGen (interleaved).
All models use a batch size of one and generate the same evaluation set on the same hardware platform. RTF is computed as inference wall-clock time divided by generated audio duration.

Generation steps are determined directly by the proposed 3D-SSG.
For the 16~kbps configuration, the four quantization groups contain latent frequency dimensions of $5$, $6$, $7$, and $2$, respectively, while all groups share the same temporal length $T$.
Here, we define $F_g$ as the group-wise frequency dimension size. 
Since interleaved inference requires $F_g+T$ steps for each group, the total number of generation steps is: 
\begin{equation}
\sum_{g=1}^{4}(F_g+T)
=4T+20.
\end{equation}
For the evaluated 10-second clips, tokenization yields $T=109$ latent frames.
The resulting generation complexity is therefore
\begin{equation}
4\times109+20=456
\end{equation}
steps.
In contrast, separated inference independently executes both the anchor and completion passes, requiring
\begin{equation}
2(F_g+T-1)
\end{equation}
steps for each group.
The total generation complexity therefore becomes
\begin{equation}
2(4T+20-4)
=
8T+32,
\end{equation}
which corresponds to 
\begin{equation}
8\times109+32=904
\end{equation}
generation steps for the same 10-second excerpt.


\section*{Acknowledgments}

This work was supported by the National Natural Science Foundation of China under Grant No. 62471343.

\bibliography{References}

\end{document}